\documentclass[twocolumn,twocolappendix]{aastex631}
\usepackage{amssymb}
\usepackage{float}
\usepackage{xcolor}
\usepackage{amsmath}
\usepackage{hyperref}
\usepackage{bibentry}

\begin{document}
\makeatletter
\let\frontmatter@title@above=\relax
\makeatother

\newcommand\lsim{\mathrel{\rlap{\lower4pt\hbox{\hskip1pt$\sim$}}
\raise1pt\hbox{$<$}}}
\newcommand\gsim{\mathrel{\rlap{\lower4pt\hbox{\hskip1pt$\sim$}}
\raise1pt\hbox{$>$}}}
\newcommand{\kms}{{\rm km~s^{-1}}}
\newcommand{\ergs}{{\rm erg~s^{-1}}}
\newcommand{\Lx}{L_X}
\newcommand{\Msun}{{\rm M_\odot}}

\title{\Large Getting Active: An X-ray census of red giant stars}

\shorttitle{Getting Active}
\shortauthors{Shariat et al.}

\author[0000-0003-1247-9349]{Cheyanne Shariat}
\affiliation{Department of Astronomy, California Institute of Technology, 1200 East California Boulevard, Pasadena, CA 91125, USA}

\author[0000-0002-6871-1752]{Kareem El-Badry}
\affiliation{Department of Astronomy, California Institute of Technology, 1200 East California Boulevard, Pasadena, CA 91125, USA}

\author[0000-0002-4544-0750]{Jim Fuller}
\affiliation{TAPIR, California Institute of Technology, 1200 East California Boulevard, Pasadena, CA 91125, USA}

\author[0000-0002-4128-7867]{Facundo P\'erez Paolino}
\affiliation{Department of Astronomy, California Institute of Technology, 1200 East California Boulevard, Pasadena, CA 91125, USA}

\author[0000-0003-4189-9668]{Antonio C. Rodriguez}
\affiliation{Center for Astrophysics, Harvard \& Smithsonian, 60 Garden Street, Cambridge, MA 02138, USA}

\author{Domani Sharkey}
\affiliation{Department of Astronomy, University of Illinois at Urbana-Champaign, Urbana, IL 61801, USA}

\correspondingauthor{Cheyanne Shariat}
\email{cshariat@caltech.edu}

\begin{abstract}
All-sky X-ray surveys reveal a substantial population of X-ray-bright red giants (RGs). We combine SRG/eROSITA and {\it Gaia} DR3 to build a census of X-ray-emitting RGs within 200~pc, reaching luminosities down to $L_X\sim5\times10^{28}~{\rm erg~s^{-1}}$. Correcting for survey sensitivity, we find that $7.5\%$ of RGs have $L_X>10^{29}~{\rm erg~s^{-1}}$, with an intrinsic luminosity distribution that is approximately log-normal and centered at $L_X\approx4\times10^{29}~{\rm erg~s^{-1}}$.
To identify the origin of their X-ray activity, we obtain high-resolution spectra of 280 RGs, including most of the X-ray-detected giants within 200 pc. We characterize the sample using these spectra, TESS light curves, and astrometry and radial velocities from {\it Gaia}.
Most X-ray giants show Ca~{\sc ii} H\&K emission, indicating magnetic activity. We find two main ways to sustain this activity in RGs. In close binaries ($P_{\rm orb}\lesssim30$~d), tidal synchronization keeps giants rapidly rotating as they expand. These systems make up $36\%$ of the X-ray giants and are the most luminous ($L_X\sim10^{30}$--$10^{31}~{\rm erg~s^{-1}}$). 
Most other X-ray giants ($64\%$) are effectively single and retain a larger fraction of their initial angular momentum. They are most active when their rotation period is short compared to their convective turnover time.
This peaks during two phases: (1) first ascent of the RGB at $1.35$--$1.6~M_\odot$, just above the Kraft break, where main-sequence stars avoid strong magnetic braking, and (2) core-He burning above $2~M_\odot$, where helium ignites without a flash, and the star never expands to the RGB tip. A rotation--activity model reproduces both groups if single giants rotate at $\sim30\%$ of the rates predicted by stellar models, indicating extra spin-down after the main sequence. The $\sim8\%$ of X-ray giants that the model cannot explain are mostly low-mass red-clump stars, possibly spun up near the RGB tip by engulfing a giant planet. X-ray activity in giants is therefore driven largely by rotation, sustained either by tides in a close binary or inherited from an intermediate-mass progenitor.
\end{abstract}

\keywords{Red giant stars (1372) --- Stellar coronae (305) --- X-ray stars (1823) --- Stellar rotation (1629) --- Binary stars (154) --- Stellar activity (1580)}

\section{Introduction}\label{sec:intro}
{In stars with convective envelopes, rotation can drive dynamos that generate magnetic fields, whose energy can dissipate to heat the corona \citep{Gallet13,Charbonneau14,Vidotto14}.}
Red giants, while harboring convective envelopes, are typically not expected to be strong X-ray emitters because their rotation slows down as they expand along the red giant branch (RGB), weakening their dynamos and X-ray emission \citep{Gondoin07,Han24}. 
However, all-sky X-ray surveys have revealed a substantial population of X-ray-emitting giants \citep{Dempsey93a,Hunsch1998}, and spectroscopic and ultraviolet surveys find many rapidly rotating, active giants \citep{Patton24,Dixon20,Dixon25}. These results suggest that some stars remain magnetically active well into post-main-sequence evolution. What keeps these old red giants active despite their slow rotation?

One explanation is interaction with a close stellar companion. 
In close binaries, tides can synchronize the giant's spin period with the binary orbital period, sustaining fast rotation and hence a strong magnetic dynamo. These systems, commonly classified as RS~CVn binaries, can reach X-ray luminosities of $\Lx\sim10^{30}$--$10^{32}~\ergs$ and exhibit strong variability and flaring \citep{Ottmann92,Dempsey93a}. Their X-ray activity depends strongly on rotation and orbital period, as expected if tidal synchronization maintains the dynamo \citep{Dempsey93a,Gondoin07}. Stellar mergers and companion engulfment can also deposit angular momentum into a giant's envelope, producing a rapidly rotating star without a present-day companion \citep{Tayar15,Patton24,Dixon25}. Other products of close-binary evolution thought to be of similar origin, such as ``sub-subgiants'' identified in clusters, are also frequently magnetically active \citep{Leiner17,Geller17a,Geller17b,Leiner22}. Binary interactions therefore provide several pathways for maintaining or enhancing X-ray activity in evolved RGB stars.
A companion could also emit the X-rays itself, for example, a white dwarf or neutron star accreting the giant's wind in symbiotic binaries \citep{Luna13,Mukai17}.

However, not all X-ray-emitting giants show evidence of companions. Earlier X-ray and ultraviolet surveys identified an empirical ``coronal dividing line'' on the HR diagram near spectral types K1--K3, beyond which X-ray emission becomes rare \citep{LinskyHaisch79,Haisch1991,Hunsch1998,Schmitt24}. X-ray-active giants tend to cluster toward hotter temperatures and larger masses \citep{Gondoin99,Pizzolato00}, above $\approx1.3~\Msun$ \citep{Schroeder98}.
{Spectropolarimetric observations also reveal magnetic fields in apparently single giants, particularly near the base of the RGB and during core-helium burning, with stronger fields at shorter rotation periods and smaller Rossby numbers \citep[the ratio of the rotation period to the convective turnover time;][]{Auriere14,Auriere15}.}
Spot modulation and chromospheric emission tell a similar story, showing that some isolated giants are magnetically active, although close binaries are generally more active at a given rotation period \citep{Gaulme20,Gehan22}. Rotating stellar models offer an explanation for their youthful activity: the convective turnover time increases near the base of the RGB and during core-helium burning, allowing even relatively slowly rotating giants to sustain magnetic dynamos. These evolutionary phases have been termed the ``magnetic strips'' \citep{Auriere15,Charbonnel17}. X-ray activity may therefore also depend on stellar mass and evolutionary state, which determine how much angular momentum a star retains and how efficiently its dynamo operates \citep[e.g.,][]{Lehtinen20}.

Determining the relative importance of these channels among the X-ray giant population requires a homogeneous, well-characterized census of X-ray-detected and undetected giants. Early X-ray missions such as {\it Einstein} and {\it ROSAT} established the properties of active stellar coronae and provided the first large samples of magnetically active binaries \citep{Ottmann92,Dempsey93a,Hunsch1998}, but were only sensitive to the brightest X-ray sources and had poor angular resolution. 
The first {\it eROSITA} all-sky survey (eRASS1) now reaches substantially fainter fluxes ($F_X\approx5\times10^{-14}~{\rm erg~s^{-1}~cm^{-2}}$ in the 0.5--2~keV band), with positional accuracy of $\sim3$--$5''$ for $\sim1$~million sources across half the sky \citep{Merloni24,Freund24}. Furthermore, the advent of {\it Gaia} astrometry now makes it possible to get precise distances for all of these RGB stars \citep{RodriguezMS,Maan25}, and identify which ones reside in stellar binaries \citep{GaiaNSS23}. Giants dominate the stellar X-ray luminosity function above $\Lx\approx5\times10^{30}~\ergs$ \citep{Locatelli25}, but the fraction of all giants that emit X-rays, their intrinsic luminosity distribution, and the relative contributions of different stellar populations remain poorly constrained.
In particular, it remains unclear how common faint, soft coronal emission is among ordinary giants, most of which lie below the sensitivity of earlier all-sky surveys.

In this work, we combine {\it Gaia} DR3 and eRASS1 to construct a uniform census of X-ray-emitting giants within 200~pc. Accounting for the varying eRASS1 sensitivity across the sky, we measure the {\it intrinsic} incidence and luminosity distribution of X-ray emission. We obtain high-resolution FEROS spectroscopy for the majority of X-ray-detected giants within this volume -- and 
a control sample of 69 giants with similar temperatures and luminosities but no detected X-rays -- and combine these observations with {\it Gaia} astrometry, radial velocities, and TESS light curves to investigate the origin of their emission. We classify the giants by binarity, compare their X-ray and optical properties, and use a rotation--activity model to test how stellar mass, evolutionary state, and tidal interactions determine which giants are X-ray active. Section~\ref{sec:methods} describes the sample and methodology, Section~\ref{sec:results} presents the observational results, and Section~\ref{sec:discussion} discusses their physical interpretation. We summarize our conclusions in Section~\ref{sec:conclusions}, with additional analysis and modeling details outlined in Appendices~\ref{app:spectra} and~\ref{app:model}.

\section{Methodology}\label{sec:methods}

Our goal is to measure the intrinsic incidence and luminosity distribution of X-ray emission in red giants, and understand its physical origin. To do so, we construct a well-defined sample of nearby giants and characterize the eRASS1 sensitivity at each star's position, allowing us to account for both X-ray detections and non-detections.
We first select nearby giants from {\it Gaia} (Section~\ref{subsec:parent}) and determine their eRASS1 detections and detection limits (Section~\ref{subsec:xray}). We then use spectroscopy and light curves to classify the giants and a rotation--activity model to interpret their X-ray emission (Sections~\ref{subsec:spectra}--\ref{subsec:model}). Appendix~\ref{app:catalog} describes the full machine-readable catalog.\footnote{The catalog and stellar parameters are available on Zenodo: \url{https://doi.org/10.5281/zenodo.23897900} (see also Appendix \ref{app:catalog}).}

\subsection{Parent sample}\label{subsec:parent}

\begin{figure*}
\centering
\includegraphics[width=0.99\textwidth]{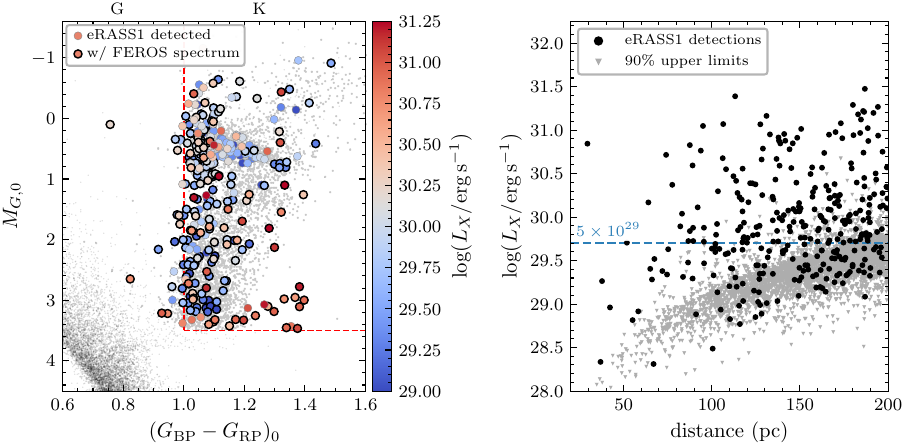}
\caption{Sample selection and eRASS1 sensitivity. {\it Left:} Extinction-corrected {\it Gaia} CMD of the $4{,}431$ giants within 200~pc (gray), with eRASS1 detections colored by $L_X$ and FEROS targets outlined in black. The {\it Gaia} 100~pc sample is shown in the background, and dashed lines mark the selection cuts, which we apply before dereddening. {\it Right:} X-ray luminosities of detections (black) and 90\% upper limits of non-detections (gray triangles) versus distance. The dashed line marks our luminosity threshold, $L_X=5\times10^{29}~\ergs$, above which each giant would have a $>90\%$ chance of being detected by eROSITA. Roughly two-thirds of the X-ray giants have high-resolution ($R\sim48{,}000$) optical spectra.}
\label{fig:sample}
\end{figure*}

We select giants from {\it Gaia} DR3 \citep{GAIADR3} using four criteria:
\begin{enumerate}
    \item {\it Distance:} Within 200~pc ($\varpi>5$~mas), with well-measured parallaxes ($\varpi/\sigma_\varpi>5$).
    \item {\it Red Giant:} $G_{\rm BP}-G_{\rm RP}>1$ and $M_G<3.5$, using photometry before dereddening.
    \item {\it Optical loading:} $G>5$. The bright limit avoids spurious eRASS1 X-ray detections caused by optical loading \citep{Merloni24,Schmitt24}.
    \item {\it Sky coverage:} $180^\circ\leq l\leq360^\circ$, the German eROSITA eRASS1 footprint.
\end{enumerate}
The resulting parent sample contains $4{,}431$ giants within 200~pc, of which $1{,}747$ are within 150~pc.

After selecting this sample, we correct the photometry for extinction using the 3D dust map of \citet{Edenhofer24}, integrated to each star's {\it Gaia} distance. We adopt $E(G_{\rm BP}-G_{\rm RP})=1.33\,E(B-V)$ and $A_G=2.67\,E(B-V)$. For the $126$ stars within 75~pc, we use the map value at 75~pc ($E(B-V)\leq0.03$).

Figure~\ref{fig:sample} (left) shows the full parent sample on the extinction-corrected {\it Gaia} CMD. Most giants lie on the red clump or lower RGB. The bluest stars, near $(G_{\rm BP}-G_{\rm RP})_0\approx1.0$--$1.1$, include Hertzsprung-gap subgiants and intermediate-mass core-He-burning giants.

\subsection{X-ray detections and sensitivity}\label{subsec:xray}

We identify X-ray counterparts using the SRG/eROSITA eRASS1 catalog \citep{Sunyaev21,Predehl21}, covering the western Galactic hemisphere \citep{Merloni24}. We select point sources (${\tt EXT}=0$) with ${\tt DET\_LIKE\_0}>10$ and match them to our {\it Gaia}-selected giants within $4''$. This yields $318$ X-ray detections among the $4{,}431$ selected giants within $200$~pc (colored points in Figure~\ref{fig:sample}, left). Chance alignments are expected to be rare: given the average density of $\approx21$ eRASS1 sources per square degree, we expect only $\approx0.4$ spurious matches in the entire sample. 

The eRASS1 catalog converts count rates to 0.2--2.3~keV fluxes assuming an absorbed power-law spectrum with photon index $\Gamma=2$ and $N_{\rm H}=3\times10^{20}~{\rm cm^{-2}}$ \citep{Merloni24}. Stellar coronae instead emit the thermal spectrum of an optically thin plasma \citep[e.g.,][]{Gudel04}, so we rescale the catalog fluxes to an APEC plasma model \citep{Smith01} with $kT=0.3$~keV (e.g., see Appendix A of \citealt{TubinArenas24}). {We multiply the catalog fluxes by $0.892$.} We then compute $\Lx=4\pi d^2F_X$, with distances $d=1/\varpi$ from the {\it Gaia} DR3 parallaxes \citep{GAIADR3}.

Not all giants have the same X-ray detection limit. 
The eRASS1 sensitivity varies with exposure time and background, while the luminosity required for detection also increases with distance since eRASS1 is a flux-limited survey. To account for these differences, we calculate the X-ray luminosity at which each giant would be detected with $90\%$ probability, $L_{X,90}$. Figure~\ref{fig:sample} (right panel) shows $L_{X,90}$ for the non-detections. We use the eRASS1 upper-limit service \citep{TubinArenas24} to obtain the source and background counts and count-to-flux conversion at each position. We then determine the number of source counts required to reach ${\tt DET\_LIKE}\geq10$ with 90\% probability -- typically $10$--$20$ counts above a background of $0.8$ counts -- and convert this to $L_{X,90}$ using the same spectral model.

For our main analysis, we adopt a common luminosity threshold of $\Lx=5\times10^{29}~\ergs$ ($\log\Lx=29.7$; Figure~\ref{fig:sample} right). We include only giants with $L_{X,90}$ below this value, ensuring that each star has at least a 90\% chance of being detected if it emits X-rays above the threshold. This leaves $4{,}107$ giants ($93\%$ of the parent sample), including $99\%$ of those within 150~pc. Unless stated otherwise, all detection fractions use this sample and count only sources above the threshold.

\subsection{Selection-corrected luminosity distribution}\label{subsec:xlf}

To recover the intrinsic distribution of X-ray luminosities, we model the eRASS1 photon counts at the positions of all $4{,}431$ giants, detected or not, and find the luminosity distribution that best predicts them.

For every giant, the eRASS1 upper-limit service gives the total counts $N_i$ in the source aperture, the expected background $B_i$ in the same aperture, and the conversion from source counts to flux (Section~\ref{subsec:xray}). With the APEC conversion and the {\it Gaia} distance, a giant of luminosity $\Lx$ produces on average $\Lx/K_i$ source counts, where 
\begin{equation}
    K_i=4\pi d_i^2f_i,
\end{equation} 
$d_i$ is the giant's distance, and $f_i$ is the 0.2--2.3~keV flux per source count at its position for the APEC spectrum. Thus, $N_i$ is drawn from a Poisson distribution with mean $B_i+\Lx/K_i$. 
For each giant, we define the detection threshold as the smallest count $N$ for which the probability of obtaining at least $N$ counts from background alone is $P\leq e^{-10}$, equivalent to ${\tt DET\_LIKE}\geq10$ in the eRASS1 catalog. This criterion reproduces the eRASS1 detections and non-detections, while the count model also reproduces their reported 90\% limits. We therefore use the observed counts of all giants directly in our forward model of the X-ray luminosity function~\citep[cf.][]{Avni80,Schmitt85,FeigelsonNelson85}.

We describe the population by its luminosity distribution ${\rm d}P/{\rm d}x$, where $x=\log(\Lx/\ergs)$, with parameters $\theta$ (the fraction of active giants, the shape of their distribution, and the luminosity of the faint population; see below). Because the luminosity of each giant is unknown, we average the Poisson probability of its observed counts over this distribution. The log-likelihood is then the sum over all $4{,}431$ giants,
\begin{equation}\label{eq:xlf}
\ln\mathcal{L}(\theta)=\sum_i\ln\int{\rm Pois}\!\left(N_i\,\middle|\,B_i+\frac{10^{x}}{K_i}\right)\frac{{\rm d}P}{{\rm d}x}(x\,|\,\theta)\,{\rm d}x,
\end{equation}
where ${\rm Pois}(N\,|\,\lambda)=\lambda^{N}e^{-\lambda}/N!$ is the probability of observing $N$ counts when $\lambda$ are expected.
Each giant therefore contributes according to its own sensitivity. For example, a giant without excess counts in a deep exposure {places a tighter upper limit on its luminosity}. The likelihood assumes that giants at all distances and sky positions share the same luminosity distribution. The X-ray fraction supports this assumption: it is 88/1{,}727 (5.1\%) within 150~pc and 103/2{,}380 (4.3\%) at 150--200~pc.

The distribution has two components,
\begin{equation}
\frac{{\rm d}P}{{\rm d}x}=f_{\rm act}\,p_{\rm act}(x)+(1-f_{\rm act})\,\delta(x-x_{\rm f}),
\end{equation}
where $f_{\rm act}$ is the fraction of active giants and $p_{\rm act}$ is their normalized luminosity distribution. We model $p_{\rm act}$ with one of four shapes: a log-normal, a skew-normal \citep{Azzalini85}, two log-normals, or a power law with low- and high-luminosity cutoffs. The remaining giants, the faint population, sit at a single luminosity $x_{\rm f}$ below what eRASS1 can measure for individual stars. The photon counts constrain only the summed emission of these giants, so $10^{x_{\rm f}}$ approximates their {\it mean luminosity}, and we report it as an upper limit. We sample each model with {\tt emcee} \citep{emcee} and compare the models with the Bayesian information criterion \citep[BIC;][]{Schwarz78}. We also perform a nonparametric fit assuming ${\rm d}P/{\rm d}x$ is constant within 0.25~dex bins between $\log(\Lx/\ergs)=28.5$ and $31.75$, and the height of each bin is free. We use the same likelihood (Equation~\ref{eq:xlf}) and a prior that penalizes sharp changes in slope between neighboring bins, whose strength we fit.

\subsection{Spectroscopy and light curves}\label{subsec:spectra}
To classify the giants and test the origin of their X-rays, we measure their stellar parameters, rotation, binarity, and chromospheric activity from optical spectra and light curves. We obtained high-resolution spectra ($R\approx48{,}000$; 3860--6770~\AA) of $280$ giants with FEROS \citep{Kaufer99} on the MPG/ESO 2.2~m telescope. Of the $318$ eRASS1-detected giants within 200~pc, 297 lie at declinations below $+20^\circ$, of which we observed $211$ (71\%), selected randomly (outlined points in Figure~\ref{fig:sample}, left). Our spectroscopic coverage is 68--86\% across X-ray luminosity bins and similar at all distances. We also observed $69$ X-ray-{\it undetected} comparison giants within 150~pc, selected from 100 giants matched in absolute magnitude and distance to the X-ray sample. 
We reduced the spectra with CERES \citep{Brahm17}, which performs bias subtraction, flat fielding, wavelength calibration, and drift corrections using simultaneous ThAr exposures. We then merged the echelle orders with inverse-variance weights and shifted the spectra to their rest frames. The spectra were taken over 27 nights between September 2025 and April 2026 under ESO program P116.29G9 (PI: El-Badry).
{The median continuum S/N per pixel is $\approx200$ at 6000~\AA\ and $\approx35$ near Ca~{\sc ii}~H\&K.}

{\it Stellar parameters.} For all giants in our sample, including those with and without FEROS spectra, we calculate $T_{\rm eff}$, $R$, and $L$ from spectral energy distributions. We fit BaSeL models \citep{Lejeune97,Lejeune98} to the {\it Gaia} $G$, $G_{\rm BP}$, and $G_{\rm RP}$ photometry, fixing the distance to the {\it Gaia} value and extinction to the \citet{Edenhofer24} map (Section~\ref{subsec:parent}; median $E(B-V)=0.01$). These SED fits yield $T_{\rm eff}$ and $R$ with typical formal uncertainties of $72$~K and $3.6\%$, respectively (Appendix~\ref{app:sed}). The temperatures depend mainly on dereddened color. We derive $\log g$ from the SED radius and CMD-derived mass (Section~\ref{subsec:model}).

For the $242$ FEROS giants with $v\sin i<10~\kms$ and single-lined (SB1) spectra, we measure [Fe/H] from the equivalent widths of Fe~{\sc i} and Fe~{\sc ii} lines, following \citet{Alves2015}. We also derive $T_{\rm eff}$ and $\log g$ from the same lines (Appendix~\ref{app:atm}). These spectroscopic temperatures agree with the SED values, with a median difference of $+30$~K and a scatter of $43$~K. The spectroscopic gravities are $+0.18$~dex higher than the photometric values. 
{For the $60$ giants with asteroseismic $\nu_{\rm max}$ \citep{Hon21}, the photometric gravities match the seismic values (median difference $-0.02$~dex), whereas the spectroscopic gravities are systematically higher ($+0.19$~dex). The latter offset is slightly larger for first-ascent giants than for core-He-burning giants ($+0.26$ vs. $+0.18$~dex).}
We therefore adopt the SED $T_{\rm eff}$ and photometric $\log g$, which are available for every giant in the sample, and measure [Fe/H] with these values fixed{.}\footnote{{Increasing $\log g$ by $0.2$~dex at fixed $T_{\rm eff}$ increases [Fe/H] by only $0.01$~dex on average.}}
These [Fe/H] are generally consistent with published values (scatter $0.07$~dex), and we report them in Table~\ref{tab:feros}. 

{\it Rotation.} We measure projected rotation velocities ($v\sin i$) by fitting two spectral regions containing strong, relatively unblended lines: the Mg~{\sc i}~b triplet and Ca~{\sc i} and Fe~{\sc i} lines near 6165~\AA. We fix $T_{\rm eff}$ to the SED value and [M/H] to the spectroscopic value, while allowing $\log g$ and macroturbulence to vary. We adopt the likelihood-weighted mean $v\sin i$ from the fits (Appendix~\ref{app:vsini}). FEROS cannot resolve rotation below $\approx3~\kms$, so we treat smaller values as upper limits.

{\it Binarity and activity.} We flag double-lined (SB2) and composite spectra via double-peaked cross-correlation functions. To assess coronal activity, we measure Ca~{\sc ii}~H\&K core emission, H$\alpha$ EW, and Li~{\sc i}~6708~\AA\ EW (Section~\ref{subsec:spectra_results}; Appendix~\ref{app:spectra}).

{\it Light curves.} We analyze TESS light curves \citep{Ricker15} for $\approx860$ giants in the flux-limited sample, including $91\%$ of the detections but only $18\%$ of the undetected giants. We selected the undetected giants as the nearest CMD neighbors of the detections, so they share a similar CMD distribution. We search for spot-modulation periods of 0.5--13~d with Lomb--Scargle periodograms. The upper limit is about half the length of a 27-day TESS sector. 

\subsection{Classifying X-ray giants}\label{subsec:classification}

\begin{figure*}
\centering
\includegraphics[width=0.99\textwidth]{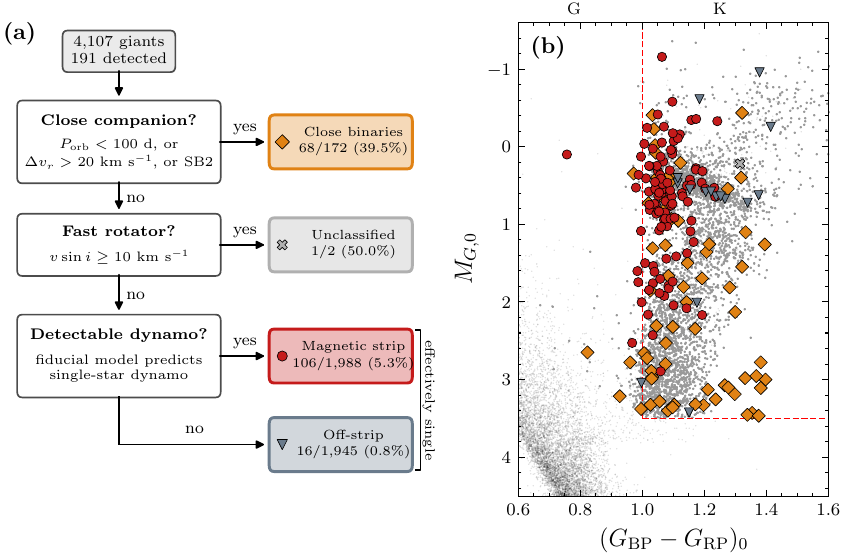}
\caption{
Classifying the giant sample. (a) Decision tree applied to all giants, independent of X-ray detection (Section~\ref{subsec:classification}). Each box gives the number of X-ray detections over the number of giants in that class, and the detection fraction. The first question identifies close binaries using the criteria in Section~\ref{subsec:classification}. The second sets aside two giants that rotate too fast for normal single-star evolution. Our {rotation--activity} model (Section~\ref{subsec:model}) then sorts the remaining, effectively single giants by whether rotation left over from the main sequence can drive a detectable dynamo. Giants predicted to be X-ray active are `magnetic-strip' giants, named after the regions (roughly vertical strips) of the HR diagram predicted to have low Rossby numbers \citep{Charbonnel17}; the others we call `off-strip' giants. (b) X-ray giants on the extinction-corrected Gaia CMD, marked by population, and gray points show the parent sample. Magnetic-strip giants cluster near the blue edge of the red clump. Close binaries are X-ray active far more often than any other population.}
\label{fig:populations}
\end{figure*}

To investigate the origin of X-ray emission, we classify every giant using the same decision tree (shown in Figure~\ref{fig:populations}a) based on available observations, excluding their X-ray properties. 
Because we apply the same criteria to detected {\it and} undetected giants, each class is a well-defined parent sample, and we can measure its X-ray demographics (fraction, luminosity function) directly. The classes are defined as:

\begin{enumerate}
    \item {\it Close binaries:} Giants with evidence of short-period binarity or unusually rapid rotation. We include {\it Gaia} DR3 orbits from the non-single-star catalog \citep{GaiaNSS23,Halbwachs23} with $P_{\rm orb}<100$~d, or $P_{\rm orb}<300$~d and $e<0.1$; {\it Gaia} radial-velocity amplitudes $\Delta v_r>20~\kms$ (${\tt rv\_amplitude\_robust}$); SB2 or composite FEROS spectra; eclipsing or ellipsoidal variables in SIMBAD \citep{Wenger00}; SB9 binaries with $P_{\rm orb}<100$~d \citep{Pourbaix04}; and TESS spot periods implying equatorial velocities $2\pi R/P_{\rm rot}>10~\kms$. 
    The orbital-period cuts are deliberately generous to include systems where tidal synchronization is plausible.

    \item {\it Effectively single giants:} Giants with no evidence of a close companion. This class includes $734$ giants with evidence of a wider companion: longer-period {\it Gaia} orbits, astrometric accelerations, $5<\Delta v_r\leq20~\kms$, ${\tt RUWE}>1.4$, or spectroscopic-binary classifications in SIMBAD or SB9 without known short periods. These companions are still unresolved, and their orbits are too wide for tides to synchronize the giant. These giants have the same X-ray properties as giants without any companion evidence (Section~\ref{subsec:single_model}), so we treat them as effectively single.  We classify giants with a predicted detection probability $p_{\rm det}\geq0.5\%$ as ``magnetic-strip'' giants and those below this threshold as ``off-strip'' giants. The distinction separates stars whose X-ray activity can be explained by normal single-star evolution from those that may require additional spin-up. 

\end{enumerate}

The `effectively single' class also includes $80$ giants without a {\it Gaia} RV, which we cannot test for RV variability. {\it Gaia} DR3 lacks RVs mostly for the fainter giants in our sample ($9\%$ missing at $G=9$--$10.5$, compared with $0.3\%$ at $G<7$), and it also removes the RVs of double-lined binaries in {\it Gaia} DR3 processing \citep{Katz23}. Only $4/80$ giants ($5\%$) are X-ray detected, close to the $2.1\%$ of effectively single giants at the same CMD positions and well below the $20\%$ of close binaries there. The six with FEROS spectra, including all four detections, are single-lined.

Two giants fit none of these classes. One is UU~Lep (HD~34198), a known chromospherically active single giant whose RV has remained constant since 1981 \citep{Fekel93}. Its FEROS $v\sin i$ of $18~\kms$ is too fast for normal single-star evolution, so it fits neither the binary nor the single-star classes. Its spectrum shows strong Ca~{\sc ii}~H\&K emission but almost no Li~{\sc i}~6708~\AA\ absorption ($A({\rm Li})=0.08\pm0.2$; \citealt{Carlberg12}), favoring a stellar merger origin. The other is HD~142527 ($v\sin i=54~\kms$; not detected), which SIMBAD lists as a Herbig Ae star \citep{Wenger00}.
{To check for contamination by young stars, we cross-match our parent sample with SPYGLASS~IV \citep{Kerr23} and the Sco--Cen membership lists of \citet{Luhman22}. In addition to HD~142527, we find the early B-type binary HD~147889 and a possible Sco--Cen member, BD$-19$~4341. Excluding these three stars has a negligible effect on our results.}

To keep the classification uniform for giants with and without FEROS spectra, we do not use the FEROS RVs in the decision tree. They nevertheless provide an independent check: FEROS and {\it Gaia} RVs of giants without any companion evidence agree within a scatter of $0.14~\kms$, but differ by more than $2~\kms$ (and $3\sigma$) for $62\%$ of close binaries and $29\%$ of giants with wide-companion evidence, compared with only $3/148$ giants without companion evidence. All three show large {\it Hipparcos}--{\it Gaia} accelerations \citep{Brandt21} and are likely long-period binaries; one is X-ray detected. We also do not use these accelerations in the decision tree, because they exist only for giants in the {\it Hipparcos} catalog. Among the $2{,}314$ giants without companion evidence that have accelerations, $376$ have $\chi^2>11.8$ ($3\sigma$ detected accelerations), and $10$ of these are X-ray detected.

\subsection{Rotation--activity model}\label{subsec:model}

We use a rotation--activity model to test whether rotation can explain the X-ray detections among effectively single giants. The basic assumption of this model is that X-rays from effectively single giants are driven by residual rotation in stars that failed to spin down on the main sequence.
For each star, we predict its surface rotation from stellar evolution models, convert it to an X-ray luminosity, and calculate the probability of exceeding our detection threshold (Appendix~\ref{app:model}). The calculation proceeds in five steps:

\begin{enumerate}
    \item {\it Mass, age, and evolutionary phase.} We infer each giant's mass, age, and evolutionary phase from its dust-corrected CMD position using rotating MIST~II (v2.5) isochrones \citep{Choi16,Dotter16,Dotter26}, with priors on metallicity and age.

    \item {\it Rotation.} We take the predicted surface rotation, $v_{\rm MIST}$, and scale it by a factor $s$, such that $v=s\,v_{\rm MIST}$. The MIST models assume initial rotation of $v/v_{\rm crit}=0.4$ for $M \geq 1.8~\Msun$ and $v=0$ for $M < 1.2~\Msun$ (to approximate main-sequence magnetic braking \citealt{Choi16,Dotter26}), with a smoothly decreasing function from $1.8$--$1.2~\Msun$. 
    They include no magnetic braking, so stars with $M>1.2~\Msun$ lose angular momentum only through winds, both on and after the main sequence \citep{Choi16}. Thus, $s<1$ represents additional spin-down relative to the models.

    \item {\it Rossby number.} {We calculate the Rossby number ${\rm Ro}=P_{\rm rot}/\tau_c$, where $P_{\rm rot}=2\pi R/v$ and $\tau_c$ is the local convective turnover time evaluated at half the convective envelope mass in the rotating stellar models of \citet{Charbonnel17}, at the corresponding evolutionary phase.}

    \item {\it X-ray luminosity.} We convert the Rossby number to X-ray luminosity using the empirical main-sequence rotation--activity relation \citep{Pizzolato03,Wright11}, with an intrinsic scatter of 0.5~dex. Because $\tau_c$ is uncertain by a factor of a few, depending on where it is evaluated in the convective envelope~\citep{Charbonnel17,Gossage25}, we allow an offset $\delta$ in $\log R_X$, where $R_X=\Lx/L_{\rm bol}$.

    \item {\it Detection probability.} Each giant's posterior is a set of MIST models $k$ with weights $w_k$ (summing to one), each with its own mass, age, and phase. For each model, steps 2--4 give a predicted luminosity $\log L_{X,k}=\log L_{{\rm bol},k}+\log R_X({\rm Ro}_k)+\delta$. Because real giants scatter about the rotation--activity relation by $\sigma=0.5$~dex, the probability that the giant is detected above our threshold is
    \begin{equation}
    p_{\rm det}=\sum_k w_k\,\Phi\!\left(\frac{\log L_{X,k}-29.7}{\sigma}\right),
    \end{equation}
    where $\Phi$ is the standard normal cumulative distribution and $29.7=\log(5\times10^{29})$. Summing $p_{\rm det}$ over a group of giants gives the number of detections the model expects.
\end{enumerate}

We adopt the rotation--activity relation of \citet{Wright11}:
\begin{equation}\label{eq:wright}
\log R_X =
\begin{cases}
-3.13, & {\rm Ro}<0.13,\\
-3.13-2.18\log({\rm Ro}/0.13), & {\rm Ro}\geq0.13.
\end{cases}
\end{equation}

The model has two free parameters, which we fit separately. We first calibrate $\delta$ using close binaries assumed to be tidally synchronized, setting $P_{\rm rot}=P_{\rm orb}$ (Section~\ref{subsec:close}). Holding $\delta$ fixed, we fit $s$ to the total number of detected giants without companion evidence. The distribution of detections across stellar masses, evolutionary phases, and temperatures is therefore a prediction of the model. 

\section{Results}\label{sec:results}

\subsection{X-ray fractions and luminosities}\label{subsec:lf}

\begin{figure}
\centering
\includegraphics[width=0.99\columnwidth]{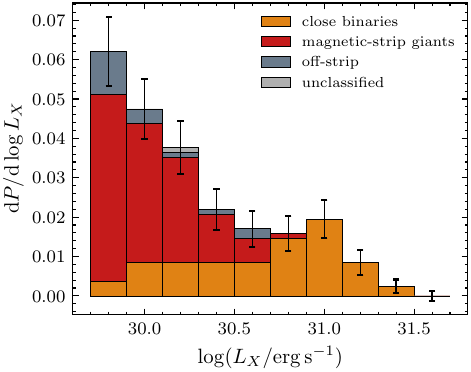}
\caption{Observed X-ray luminosity function of the $4{,}107$ giants in the flux-limited sample, normalized by the total number of giants (Equation~\ref{eq:lf}). Error bars show Poisson uncertainties. Integrating gives the detection fraction, $4.7\%$.}
\label{fig:lf}
\end{figure}

Of the $4{,}107$ giants in our flux-limited sample, $191$ are detected in X-rays ($4.7\%$). Figure~\ref{fig:lf} shows the observed X-ray luminosity function, defined as the fraction of all giants per logarithmic luminosity interval:
\begin{equation}\label{eq:lf}
\frac{{\rm d}P}{{\rm d}\log \Lx}=
\frac{N_{\rm bin}}{N_{\rm tot}\,\Delta\log \Lx},
\end{equation}
where $N_{\rm bin}$ is the number of detections in a bin of width $\Delta\log\Lx$ and $N_{\rm tot}$ is the number of giants in the sample. Its integral gives the X-ray detection fraction. The detections have a median $\log(\Lx/\ergs)=30.13$ and extend to $\log(\Lx/\ergs)=31.5$. Close binaries account for $36\%$ of detections but dominate at high luminosities ($45/53$ above $\Lx=3\times10^{30}~\ergs$). Effectively single giants dominate at lower luminosities.

\begin{figure}
\centering
\includegraphics[width=0.99\linewidth]{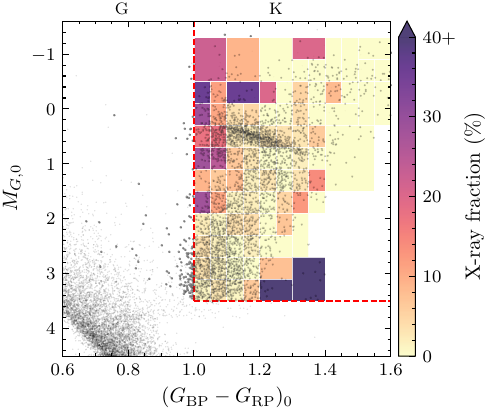}
\caption{X-ray detection fraction across the extinction-corrected {\it Gaia} CMD, above $\Lx=5\times10^{29}~\ergs$. Cells are 0.05~mag$\times$0.4~mag; those with fewer than five giants are merged with neighboring cells into blocks of up to $0.2$~mag $\times$ $1.6$~mag. The {\it Gaia} 100~pc sample is shown in the background. Giants are most commonly X-ray active along the blue strip of the giant branch and in the faint red region beyond the lower RGB, while the red clump is relatively quiet.}
\label{fig:cmdfrac}
\end{figure}

Figure~\ref{fig:cmdfrac} shows how the detection fraction varies across the CMD. Along the blue edge of the giant branch ($(G_{\rm BP}-G_{\rm RP})_0\approx1.0$--$1.1$ and $M_{G,0}\approx-0.5$--$1.5$), $18\%$ of giants are detected, with some regions reaching $\approx50\%$. The highest fractions occur in the faint, red region beyond the lower giant branch ($(G_{\rm BP}-G_{\rm RP})_0>1.25$ and $M_{G,0}>2$). All 12 X-ray detections there are close binaries, and every identified close binary in this region is detected, as shown in Figure~\ref{fig:populations}. Similar stars in clusters are known as ``sub-subgiants'' \citep{Geller17a,Leiner17,Leiner22}.
None of the $28$ stars in this CMD region matches to young-star membership catalogs (Section~\ref{subsec:classification}).

Hot giants ($T_{\rm eff}\geq5000$~K) are detected $\approx2.8\times$ as often as cooler giants ($8.4\%$ vs. $3\%$; Figure~\ref{fig:cmdfrac}). In contrast, the red clump has relatively few X-ray detections. Only $2.7\%$ of giants in the clump ($1.107<(G_{\rm BP}-G_{\rm RP})_0<1.291$ and $0.185<M_{G,0}<0.83$; \citealt{Salomon20}) are detected, compared with $5.2\%$ outside it.

\begin{figure*}
\centering
\includegraphics[width=0.99\linewidth]{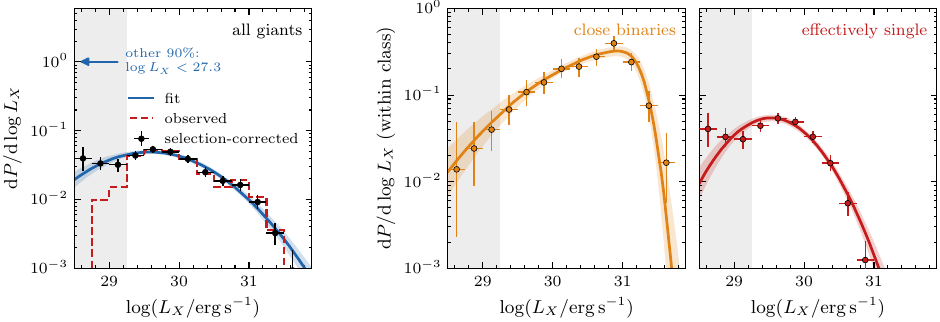}
\caption{Intrinsic X-ray luminosity distributions of giants. {\it Left:} All $4{,}431$ giants, showing the observed detections per giant (red dashed), the selection-corrected distribution in 0.25~dex bins (points; posterior medians and 68\% intervals), and the fitted distribution of active giants (blue curve and band). 
The arrow marks the remaining $90\%$ of giants, whose average luminosity lies below $10^{27.3}~\ergs$, off the left edge of the plot.
{\it Right two panels:} Close binaries and effectively single giants in the flux-limited sample, each normalized by its parent population. Gray shading marks $\Lx<10^{29.25}~\ergs$, where the inferred distribution depends on the assumed background.}
\label{fig:xlf}
\end{figure*}

These fractions include only giants above our adopted luminosity threshold. To infer the {\it intrinsic} distribution, including fainter sources, we fit the eRASS1 photon counts of all $4{,}431$ giants, accounting for the background and sensitivity at each position (Section~\ref{subsec:xlf}; \citealt{Avni80,Schmitt85}). The left panel of Figure~\ref{fig:xlf} compares the observed and intrinsic distributions. They agree at high luminosities but diverge below the survey's detection limit.

We find that $7.5\pm0.4\%$ of giants have $\Lx>10^{29}~\ergs$. This fraction depends little on the assumed shape: the best fits of all four shapes give $7.3$--$7.5\%$, and the nonparametric fit gives $7.1\%$. The log-normal fits better than the other models ($\Delta{\rm BIC}\geq5$) and predicts $304\pm17$ detections, compared with $318$ observed. 

The non-detections contain $5.8\%$ more counts than expected from the background alone. This could reflect faint stellar emission or a small error in the estimated background. We repeat the fit with backgrounds scaled by 0.97--1.06; at 1.06, the background accounts for all the excess counts.
The active fraction remains at $9.3$--$9.8\%$, with a center of $\log(\Lx/\ergs)=29.58$--$29.63$ and a width of $0.76$--$0.79$~dex. The faint population, however, shifts between $\log(\Lx/\ergs)=26.9$ and $27.2$. We therefore do not interpret this component and shade $\Lx<10^{29.25}~\ergs$ in Figure~\ref{fig:xlf}, where the inferred distribution depends on the background. 
The majority of red giants ($90\%$) are X-ray faint.

The luminosity distributions also differ between stellar populations (Figure~\ref{fig:xlf}, right two panels). Close binaries peak at $\log(\Lx/\ergs)\approx30.96$ and decline sharply at higher luminosities. A skew-normal fits better than a power law or log-normal ($\Delta{\rm BIC}=3$ and $12$, respectively). 
A log-normal fit to the effectively single giants is centered at $\log(\Lx/\ergs)=29.52$, with a width of $0.55$~dex.
Their luminosities peak roughly 30 times below those of close binaries, consistent with X-ray activity that does not require tidal synchronization.

We note that the X-ray detection fraction increases in smaller volumes because nearby giants can be detected at lower X-ray luminosities. Within 150~pc, $42\%$ of the $1{,}747$ giants are sensitive to $\Lx=1.3\times10^{29}~\ergs$. Of these $740$ giants, $65$ are detected ($8.8\%$), roughly twice the fraction above our main threshold ($\Lx=5\times10^{29}~\ergs$).

Finally, we estimate the local space density of X-ray-emitting giants, accounting for the $G>5$ magnitude limit, the 200~pc distance limit, and X-ray sensitivity as a function of distance. Assuming an exponential Galactic disk with scale height $h_z=300$~pc and the half-sky eRASS1 footprint, we obtain a midplane density of $n_X=(1.7\pm0.1)\times10^{-5}~{\rm pc^{-3}}$ above $\Lx=5\times10^{29}~\ergs$, corresponding to $4.6\%$ of giants in the selected CMD region.
We compare this population with all X-ray-emitting stars in Section~\ref{subsec:budget}.

\subsection{The X-ray populations}\label{subsec:populations}

The X-ray giants fall into populations with different detection rates and stellar properties (Table~\ref{tab:populations}; Figure~\ref{fig:populations}). Figure~\ref{fig:populations} shows how the decision tree sorts all $4{,}107$ giants (panel a) and where the X-ray giants of each class lie on the CMD (panel b). Of the $191$ X-ray detections, $68$ ($36\%$) are close binaries, $106$ ($55\%$) are magnetic-strip giants, $16$ ($8\%$) are off-strip giants, and one remains unclassified. Magnetic-strip and off-strip giants are both effectively single, divided by their predicted X-ray activity (Section~\ref{subsec:classification}).

We can also consider the X-ray detection fraction within each population.
Close binaries are much more likely to emit X-rays: $39.5\%$ ($68/172$) are detected, compared with $5.3\%$ of magnetic-strip giants and $0.8\%$ of off-strip giants. The close-binary detection fraction decreases to $33\%$ when using only binary indicators available for the full sample (Section~\ref{subsec:classification}). For individual indicators, detection fractions are $28\%$ for short or circular {\it Gaia} orbits, $36\%$ for $\Delta v_r>20~\kms$, and $80\%$ ($12/15$) for eclipsing or ellipsoidal variables and short-period SB9 binaries.
{\it Close binaries are detected at nearly the same rate whether hot or cool} ($42\%$ versus $38\%$). In contrast, hot magnetic-strip giants are $\approx3.4\times$ more likely to be detected than cool ones ($9.2\%$ versus $2.7\%$). Thus, the higher X-ray fraction among hot giants is driven mainly by effectively single giants.

The populations also differ in their stellar and X-ray properties. Close binaries span the giant branch (Figure~\ref{fig:populations}b) and account for {\it all} $12$ X-ray detections redward of the lower RGB, at $(G_{\rm BP}-G_{\rm RP})_0>1.2$ and $M_{G,0}>2.8$ ($12/27$ detected). They rotate rapidly (median $v\sin i=13.3~\kms$), show $\approx64\times$ more TESS variability than undetected giants of similar brightness (Section~\ref{subsec:spectra}; Table~\ref{tab:populations}), and have harder X-ray spectra ($\sim35\%$ of counts above 1~keV). In contrast, magnetic-strip giants cluster near the blue edge of the red clump. They rotate slowly (typically unresolved below $\approx3~\kms$), show much weaker variability, and have softer X-ray spectra (hard-count fraction $0.21$).

\begin{deluxetable}{lccccc}
\tablewidth{0.99\columnwidth}
\tablecolumns{6}
\tablecaption{X-ray detection fractions and properties by population.\label{tab:populations}}
\tablehead{\colhead{Population} & \colhead{$N_{\rm det}/N$} & \colhead{\%} & \colhead{$\log R_X$} & \colhead{$v\sin i$} & \colhead{TESS var.}}
\startdata
Close binaries & $68/172$ & $39.5$ & $-3.9$ & $13.3$ & $64$ \\
Magnetic strip & $106/1{,}988$ & $5.3$ & $-5.2$ & $3.2$ & $1.1$ \\
Off-strip & $16/1{,}945$ & $0.8$ & $-5.4$ & $5.0$ & $2.6$ \\
Unclassified & $1/2$ & $50.0$ & $-5.2$ & $18.1$ & $8.9$ \\
\hline
Total & $191/4{,}107$ & $4.7$ & & & \\
\enddata
\tablecomments{$N_{\rm det}$ is the number of detections above $\Lx=5\times10^{29}~\ergs$ relative to all giants in that class ($N$). The last three columns give medians for the detections: $\log R_X=\log(\Lx/L_{\rm bol})$, FEROS $v\sin i$ (km~s$^{-1}$), and the rms of 1-day-binned TESS flux relative to undetected giants of the same TESS magnitude (Section~\ref{subsec:spectra}).}
\end{deluxetable}

\subsection{Close binaries: tidal synchronization}\label{subsec:close}

\begin{figure*}
\centering
\includegraphics[width=0.99\textwidth]{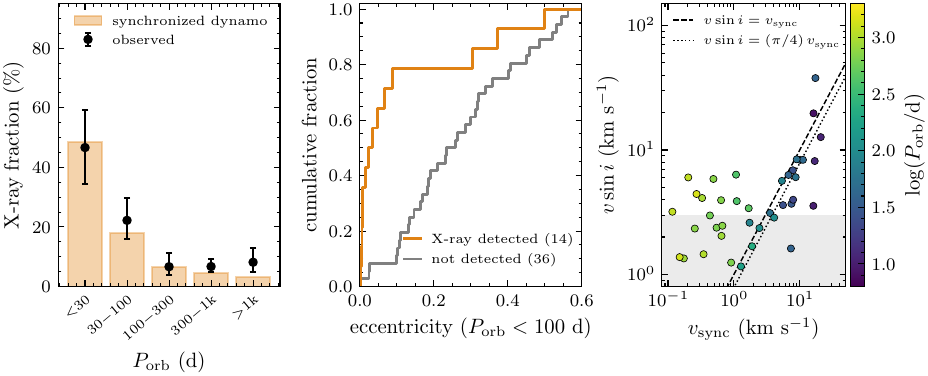}
\caption{X-ray activity and tidal synchronization in binaries with {\it Gaia} orbits. {\it Left:} Detection fraction versus orbital period (black points), compared with the synchronized-dynamo model (orange bars). {\it Middle:} Eccentricity distributions of detected and undetected binaries with $P_{\rm orb}<100$~d. {\it Right:} FEROS $v\sin i$ versus the synchronous speed, $v_{\rm sync}=2\pi R/P_{\rm orb}$, colored by orbital period; the shaded region marks unresolved rotation. Short-period X-ray binaries are mostly circular and rotate synchronously with the binary orbit, producing X-ray active red giants.}
\label{fig:close}
\end{figure*}

If tides maintain the rotation that powers X-rays in close binaries, shorter-period systems should be detected more often, and the detected giants should be circularized and synchronized. We test these expectations with the $264$ giants in our flux-limited sample that have {\it Gaia} orbital solutions (Figure~\ref{fig:close}). These comprise $101$ single-lined spectroscopic (SB1), $72$ astrometric, $86$ combined astrometric--spectroscopic, and $5$ double-lined (SB2) solutions.

The X-ray detection fraction decreases sharply with orbital period (Figure~\ref{fig:close}, left): $47\%$ below 30~d, $22\%$ at 30--100~d, and only $7\%$ beyond 100~d. Even at periods above 100~d, binaries are detected more often than giants without companion evidence ($2.7\%$). Detected short-period binaries also tend to have circular orbits: $12/15$ with $P_{\rm orb}<100$~d are circular, with median eccentricity $0.03$, compared with $0.25$ for non-detections ($p=10^{-3}$; Figure~\ref{fig:close}, middle).

Their measured rotation provides further evidence for tidal synchronization. For $16$ binaries with FEROS spectra and $P_{\rm orb}<60$~d, the median ratio of projected rotation to synchronous velocity is $v\sin i/v_{\rm sync}=0.72$, where $v_{\rm sync}=2\pi R/P_{\rm orb}$. This is close to the expected $\langle\sin i\rangle=\pi/4\approx0.785$ for synchronized stars with random inclinations (Figure~\ref{fig:close}, right). In contrast, binaries with $P_{\rm orb}>200$~d have synchronous velocities below our resolution ($v_{\rm sync}<2~\kms$), yet $9/19$ have measured $v\sin i\geq3~\kms$, at least $2$ times their synchronous velocities. These giants are therefore rotating faster than their orbits.

We next test whether tidal synchronization can explain the X-ray luminosities of close binaries. Because tides synchronize rotation before circularizing the orbit \citep{Zahn77,Hut81}, we assume binaries with circular orbits ($e<0.1$) are synchronized. We set $P_{\rm rot}=P_{\rm orb}$ to calculate their X-ray detection probability $p_{\rm sync}$. We also allow for activity from the giant's own rotation, combining this with the single-star probability $p_{\rm det}$ as $1-(1-p_{\rm sync})(1-p_{\rm det})$, with $p_{\rm sync}=0$ for eccentric binaries. We exclude one unphysical {\it Gaia} orbit with $P_{\rm orb}=3$~d, for which the giant would overfill its Roche lobe regardless of companion mass \citep{Eggleton83Roche}.

We fit the offset $\delta$ with the $8$ binaries most likely to be synchronized. These have high-significance spectroscopic {\it Gaia} orbits with $P_{\rm orb}<120$~d, circular orbits, and $v\sin i$ consistent with synchronous rotation. For each binary, we compute the Rossby number from $P_{\rm rot}=P_{\rm orb}$ and the convective turnover time at half the envelope mass. Equation~\ref{eq:wright} plus $\delta$ then predicts its $\log R_X$. We choose the $\delta$ that best matches the measured $\log R_X$ of the $7$ detected binaries and the upper limit of the undetected one. This gives $\delta=-0.42$~dex. The result barely changes if we use all $13$ circular binaries with spectroscopic orbits ($\delta=-0.41$~dex) or all $48$ circular binaries ($\delta=-0.44$~dex). The negative offset means that these giants emit a smaller fraction of their bolometric luminosity in X-rays than main-sequence stars at the same Rossby number. Alternatively, our convective turnover times may be too long.

With this $\delta$, the model predicts $16.5$ detections among all $48$ circular binaries, and we observe $15$. It also reproduces how the detection fraction falls with orbital period (Figure~\ref{fig:close}, left). Below 30~d, it predicts that $49\%$ of binaries are detected, and we observe $47\%$. For the $12$ detected circular binaries with $P_{\rm orb}<100$~d, the predicted and measured $\log R_X$ are strongly correlated (Spearman $\rho=0.95$).

\subsection{Single giants: mass and evolutionary state}\label{subsec:singles}

\begin{figure}
\centering
\includegraphics[width=0.99\columnwidth]{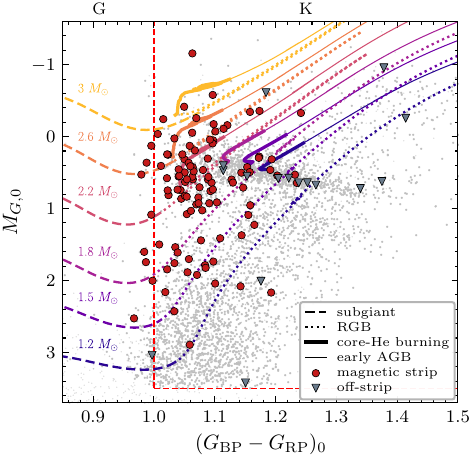}
\caption{Mass and evolutionary state of X-ray giants without close companions. Symbols show detected magnetic-strip giants (circles) and off-strip giants (triangles) on the extinction-corrected CMD. Gray points are undetected giants of the same classes, and red dashed lines mark the giant selection region. Rotating MIST~II tracks ($v/v_{\rm crit}=0.4$, solar metallicity; \citealt{Dotter26}) are labeled by mass and show the subgiant (dashed), RGB (dotted), core-He-burning (thick solid), and early-AGB (thin solid) phases. X-ray-detected giants lie on the subgiant branch and lower RGB at $M \gtrsim 1.35~\Msun$, and in core-He burning at $M \gtrsim 2~\Msun$.}\label{fig:tracks}
\end{figure}

Among the $3{,}160$ giants with {\it Gaia} radial velocities and no {\it Gaia} evidence for a companion, $86$ ($2.7\%$) are X-ray detected. These detections are concentrated in two regions of the CMD (Figures~\ref{fig:cmdfrac} and~\ref{fig:tracks}): along the subgiant and lower-RGB tracks of stars with $M  \gtrsim1.35~\Msun$\footnote{The sample contains only $3$ first-ascent single giants with $M \geq 1.8~\Msun$, because such stars cross the Hertzsprung gap quickly}, and along the core-He-burning tracks of stars with $M  \gtrsim 2~\Msun$. Figure~\ref{fig:tracks} shows the MIST~II models \citep{Dotter26} used in this work. At solar metallicity, their core-He-burning phase at 2.2--3~$\Msun$ reaches 5,060--5,090~K, about 100~K hotter than in the earlier MIST v1.2 models (4,960--4,990~K; \citealt{Choi16}), and extends close to the blue edge of the magnetic strip. The detected magnetic-strip giants have near-solar metallicities: the median {\it Gaia} GSP-Spec $[{\rm M/H}]$ is $+0.02\pm0.02$ ($N=46$; \citealt{RecioBlanco23}), and the median {\it Gaia} XP value is $-0.11\pm0.04$ ($N=16$; \citealt{Andrae23}). In contrast, the low-mass red clump is relatively quiet, with only $2.7\%$ of giants detected in X-rays.

\begin{figure}
\centering
\includegraphics[width=0.99\columnwidth]{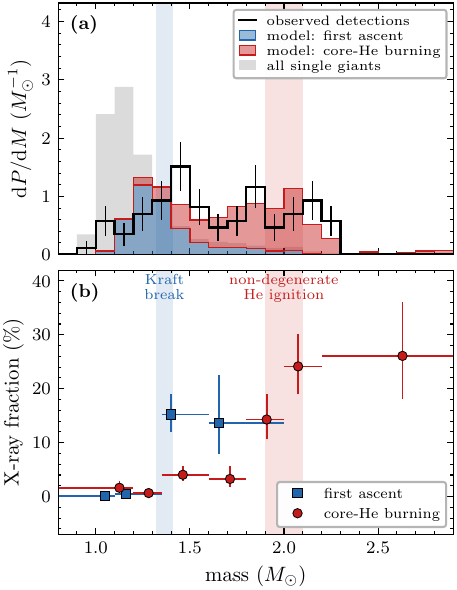}
\caption{X-ray activity of apparently single giants depends on mass and evolutionary state. (a) Mass distribution of the detected giants (black histogram, with Poisson errors), compared with all single giants (gray) and with the detections expected from the rotation--activity model, stacked by the model's evolutionary phase (first ascent in blue, core-He burning in red). Each distribution is normalized to unit area. (b) X-ray detection fraction versus mass for first-ascent (blue) and core-He-burning (red) giants, with 68\% Wilson intervals. Here the phase of each giant comes from its CMD posterior: first ascent for $P_{\rm CHeB}<0.2$ and core-He burning for $P_{\rm CHeB}>0.6$. Shaded bands mark the Kraft break \citep{BeyerWhite24} and the transition to non-degenerate helium ignition \citep{Girardi99}. The rotation--activity model is fitted only to the total number of detections.}
\label{fig:singles}
\end{figure}

To quantify this pattern, we use the CMD-based mass and evolutionary-phase posteriors from Section~\ref{subsec:model}. We separate first-ascent giants (subgiants and RGB stars, $P_{\rm CHeB}<0.2$; $N=2{,}019$) from core-He-burning giants ($P_{\rm CHeB}>0.6$; $N=780$). Although low-mass giants dominate the underlying population, the X-ray detections are concentrated at higher masses (Figure~\ref{fig:singles}a). The detection fraction reveals two distinct mass thresholds (Figure~\ref{fig:singles}b).
Among first-ascent giants, the detection fraction increases from $0.4\%$ below the Kraft break ($\approx1.35~\Msun$) to $15.2\%$ ($16/105$) at 1.35--1.6~$\Msun$. Core-He-burning giants remain mostly X-ray faint below $\approx2~\Msun$, but the detection fraction rises to $24.7\%$ ($20/81$) above 2.0~$\Msun$.

These two mass thresholds correspond to changes in stellar evolution. The first is the Kraft break ($\approx1.32$--$1.41~\Msun$; \citealt{Kraft67,BeyerWhite24}). Below it, stars lose much of their rotation through magnetized winds on the main sequence~\citep{Kraft67}, while more massive stars experience weaker magnetic braking, remain rapid rotators \citep{Royer07}, and therefore enter the giant phase rotating faster. The second transition occurs near $2~\Msun$, where the way helium ignites changes. Lower-mass stars ignite helium in a degenerate core after expanding to the tip of the RGB (a ``helium flash''), while more massive stars ignite it without a helium flash and never reach such large radii \citep{Sweigart90,Girardi99}. This allows the more massive stars to retain faster rotation during core-He burning (e.g., Figure~\ref{fig:rothist}).
Correspondingly, while $79\%$ of apparently single giants lie below the Kraft break, they account for only $17/86$ X-ray detections (Figure~\ref{fig:singles}a).

Asteroseismic masses provide an independent check on this mass dependence. Among giants with $\nu_{\rm max}$ measurements from \citet{Hon21}, the X-ray fraction rises from $0.7\%$ ($7/1{,}027$) below $1.6~\Msun$ to $1.2\%$ at 1.6--2.0~$\Msun$ and $8.5\%$ ($10/117$) above $2~\Msun$. Thus, the preference for higher-mass giants is not solely a consequence of our isochrone-based mass estimates.

\subsection{Can rotation explain the X-ray activity?}\label{subsec:single_model}

We test whether rotation can explain the X-ray detections among apparently single giants. We use the rotation--activity relation calibrated on synchronized binaries (Section~\ref{subsec:close}) and fit only one parameter: a scale factor $s$ applied to the MIST rotation rates, chosen to reproduce the total number of detections. The mass, evolutionary-phase, and temperature distributions are then predicted without further tuning.

The best fit gives $s=0.28$ ($0.23$--$0.33$), or $28\%$ of the rotation rates predicted by MIST without post-main-sequence braking. The model broadly reproduces the two peaks in the observed mass distribution (Figure~\ref{fig:singles}a), predicting $21$ detections near $2~\Msun$ vs. $18$ observed (1.9--2.2~$\Msun$). 
{The model predicts a first-ascent mass peak $\approx0.2~\Msun$ below the observed one and overpredicts detections just below the Kraft break ($17$ vs. $8$ at 1.2--1.35~$\Msun$). MIST adopts the same initial rotation prescription at all metallicities \citep{Dotter26}, which may overestimate rotation rates near the Kraft break given the metallicity dependence of magnetic braking \citep{AmardMatt20,BeyerWhite24}. A systematic overestimate of the CMD-derived masses could also contribute.}
Below $1.2~\Msun$, MIST assumes zero initial rotation and thus predicts almost no X-ray activity.

\begin{figure}
\centering
\includegraphics[width=0.99\columnwidth]{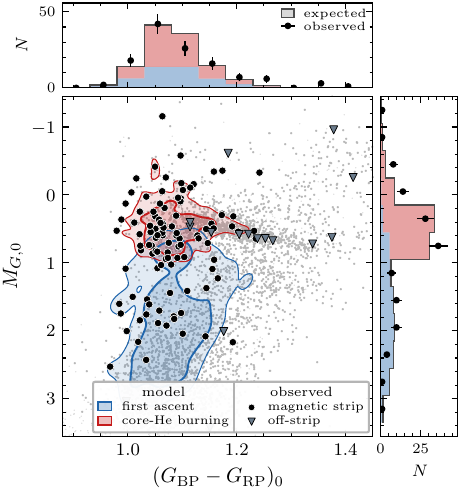}
\caption{Observed and predicted locations of effectively single X-ray giants on the extinction-corrected CMD. Gray points show the $3{,}933$ effectively single giants. Contours enclose 50\% and 80\% of the detections that the model expects from first-ascent (blue) and core-He-burning (red) giants. Black circles mark detected magnetic-strip giants, and gray triangles mark detected off-strip giants. The top and right histograms compare predicted counts (stacked by evolutionary phase) with observations (black points). 
The model broadly reproduces both how many single giants should be X-ray emitting ($117$ predicted vs $122$ observed) and where they should lie on the CMD.}
\label{fig:fmcmd}
\end{figure}

The model also reproduces the broad distribution of detections across the CMD (Figure~\ref{fig:fmcmd}). For all $3{,}933$ effectively single giants, it predicts $117$ detections vs. $122$ observed. The regions enclosing 50\% and 80\% of predicted detections contain $45\%$ ($55/122$) and $72\%$ ($88/122$) of observed detections, respectively, in reasonable agreement with the model.
However, the model predicts slightly too many cool giants and too few hot giants. Adjusting the CMD color scale or allowing residual rotation in low-mass stars improves the fit (Appendix~\ref{app:model}). Also, the model {cannot} explain the X-ray detections among low-mass red-clump giants, which we discuss further in Section \ref{subsec:floor_origin}.

FEROS rotation measurements provide an independent test of the inferred spin-down. Including the effect of random viewing angles, the model predicts $v\sin i/v_{\rm MIST}\approx0.22$--$0.34$ for the fiducial and best-fitting models. Among the $45$ detected single giants with FEROS spectra and nonzero MIST rotation rates, the median measured ratio is $v\sin i/v_{\rm MIST}=0.31$, consistent with this prediction. Undetected giants have a median ratio of $0.36$, although this is an upper limit because $71\%$ have unresolved rotation rates ($v\sin i<3~\kms$).

We also compare each detected single giant with its eight closest undetected counterparts in color and luminosity. Hot X-ray giants rotate faster (mean $v\sin i$ percentile $0.69$; $N=31$), show stronger TESS variability ($0.77$), and have slightly stronger Li~{\sc i} absorption ($0.65$; see Section \ref{subsec:spectra_results}). Their RUWE ($0.47$), RV amplitudes ($0.56$), and {\it Hipparcos}--{\it Gaia} accelerations ($0.53$; \citealt{Brandt21}) are similar to those of undetected giants. 
Luminous cool giants show the same pattern: faster rotation ($0.80$) and stronger variability ($0.75$), but no RUWE excess ($0.56$). Thus, active single giants rotate faster without showing stronger evidence of unresolved companions.

Giants with evidence of wider companions also resemble single giants, which is why we include them among the `effectively single' class. Applying the single-star model to their giant components predicts $30.3$ detections vs. $39/734$ observed. They have similar X-ray hardness, rotation, variability, and masses (medians $1.7$ vs. $1.7~\Msun$), and nearly identical X-ray luminosity distributions. Their X-rays therefore likely come from the giant's own dynamo rather than tidal spin-up. The $\approx9$ detections above the prediction may come from long-period binaries that rotate faster than their orbits (Section~\ref{subsec:close}).

The main exceptions are the off-strip single giants, which the model predicts should be X-ray faint (triangles in Figure~\ref{fig:fmcmd}). It predicts only $2.2$ detections vs. $16$ observed. Most are low-mass giants, with $10$ on the red clump; $6/16$ detections lie within 0.1~dex of the X-ray detection threshold.  Six have evidence for a wide companion (inflated RUWE).
These unexpected detections have soft X-ray spectra, and the $10$ without companion evidence show no excess in RUWE or {\it Hipparcos}--{\it Gaia} accelerations. 
However, $10/16$ have {\it Gaia} line broadening $v_{\rm broad}\geq10~\kms$, compared with $21\%$ of undetected giants in the same class. We have FEROS spectra for $6$ of them, and $4/6$ show enhanced rotation ($v\sin i=4.1$--$10.0~\kms$), while the other two have unresolved rotation ($v\sin i<3~\kms$).\footnote{The FEROS measurements provide more reliable rotation estimates because we account for macroturbulence separately, whereas {\it Gaia}'s $v_{\rm broad}$ includes both contributions.}
They also show stronger TESS variability. 
Both measurements suggest that some low-mass red-clump giants rotate faster than predicted. We discuss possible spin-up mechanisms in Section~\ref{subsec:floor_origin}.

\subsection{Spectroscopic evidence for magnetic activity}\label{subsec:spectra_results}

We use FEROS spectra to test whether the giants' X-rays come from magnetic activity. Magnetically active stars should show chromospheric emission in the cores of Ca~{\sc ii}~H\&K \citep{Auriere15}, as well as changes in H$\alpha$ caused by chromospheric heating \citep{Cram1985,CramGiampapa87}. We also examine Li~{\sc i}~6708~\AA, which may provide clues to their evolutionary histories \citep{Carlberg12,Sneden2022}.

\begin{figure*}
\centering
\includegraphics[width=0.99\textwidth]{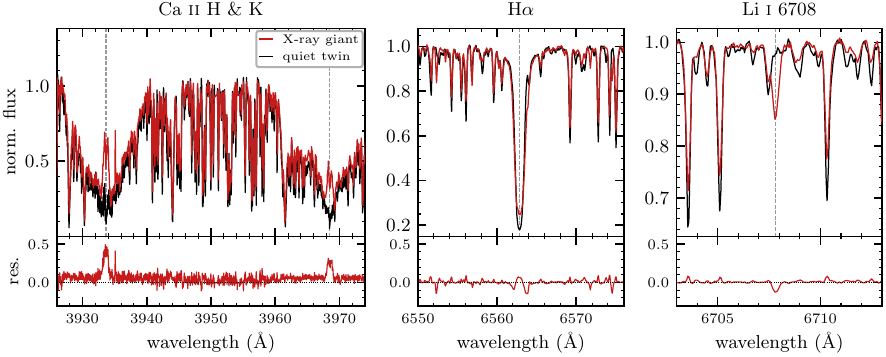}
\caption{FEROS spectra of an X-ray-detected magnetic-strip giant (red; Gaia DR3 5736048503072993152) and an undetected twin (black; Gaia DR3 3208587277330249856). Both are continuum-normalized, with residuals (red minus black) shown below. The X-ray giant shows Ca~{\sc ii}~H\&K emission, a filled-in H$\alpha$ core, and stronger Li~{\sc i} absorption. Ca~{\sc ii}~H\&K emission and H$\alpha$ core filling indicate chromospheric heating, while excess Li~{\sc i} absorption could trace cool starspots.}
\label{fig:pair}
\end{figure*}

Our sample includes $211$ X-ray-detected giants and $69$ undetected controls with X-ray luminosity limits $L_X < 5\times10^{29}~\ergs$. To isolate activity-related differences, we compare each spectrum with a BT-Settl model and, where available, an undetected FEROS ``twin'' matched in temperature, gravity, metallicity, and luminosity (Appendix~\ref{app:spectra}). Figure~\ref{fig:pair} shows an example. The two giants have similar spectra, but the X-ray giant shows Ca~{\sc ii}~H\&K emission, a filled-in H$\alpha$ core with deeper inner wings, and stronger Li~{\sc i} absorption. 

\begin{figure*}
\centering
\includegraphics[width=0.9\textwidth]{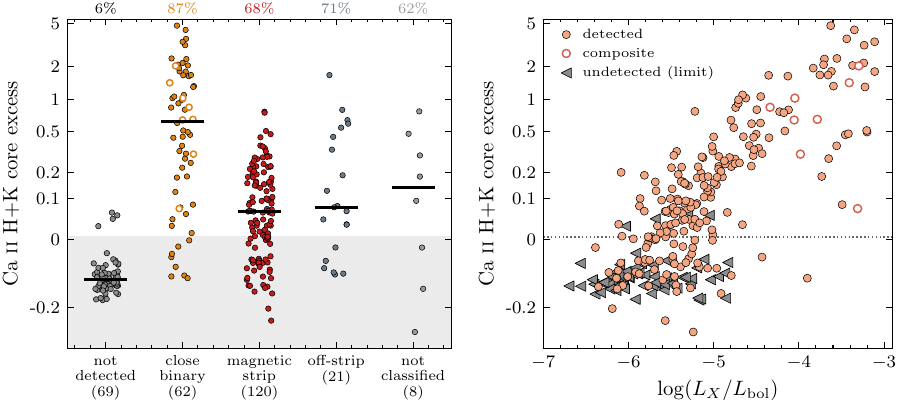}
\caption{Ca~{\sc ii}~H\&K core emission in the FEROS sample. {\it Left:} Core excess relative to BT-Settl models for undetected controls (gray) and X-ray giants grouped by class. Open circles mark composite spectra, bars show medians, and percentages give the fraction above the 95th percentile of the controls (shaded). Both panels use asinh scaling to show weak excesses and strong emission together. The scale is approximately linear near zero and logarithmic for absolute excesses much larger than $0.1$. {\it Right:} Core excess as a function of $\log(\Lx/L_{\rm bol})$, with triangles marking 90\% X-ray upper limits. Stronger Ca~{\sc ii} emission accompanies stronger X-ray activity, as expected for chromospheric heating.}\label{fig:hk}
\end{figure*}

We measure the Ca~{\sc ii}~H\&K core excess from the model-subtracted flux within $\pm0.5$~\AA\ of each line center, relative to the nearby 3940--3960~\AA\ region. We define significant emission as an excess above $0.01$, the 95th percentile of the undetected controls. The left panel of Figure~\ref{fig:hk} shows that $74\%$ of X-ray giants exceed this threshold, compared with $6\%$ of controls. Emission is especially common among close binaries ($87\%$) and magnetic-strip giants ($68\%$). The excess also increases strongly with $\Lx/L_{\rm bol}$ (Spearman correlation $\rho=0.75$; Figure~\ref{fig:hk}, right), linking chromospheric and coronal activity. 

\begin{figure*}
\centering
\includegraphics[width=0.99\textwidth]{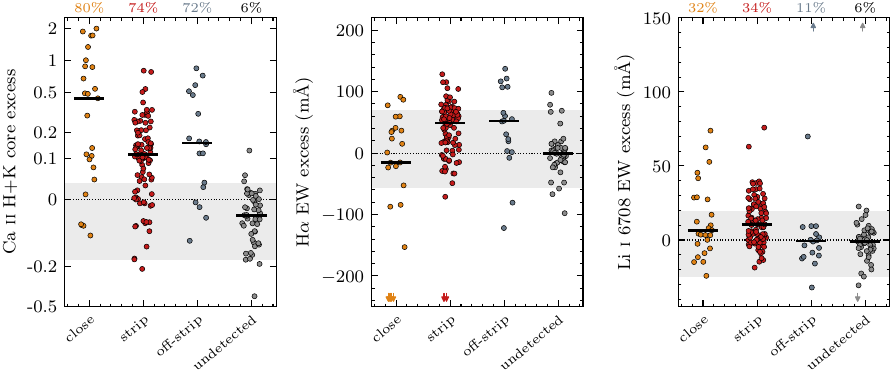}
\caption{Spectral differences between X-ray giants and matched undetected twins. From left to right: Ca~{\sc ii}~H\&K core excess, H$\alpha$ equivalent-width difference (positive for stronger absorption), and Li~{\sc i}~6708~\AA\ equivalent-width difference. H$\alpha$ and Li~{\sc i} are measured without broadening or rescaling the twins. Giants are grouped by class, with quiet--quiet pairs as controls. Bars show medians, gray bands the 5th--95th percentiles of the controls, and percentages the fractions above the control 95th percentile for Ca~{\sc ii} and Li~{\sc i}. The Ca~{\sc ii} panel uses the same asinh scale as Figure~\ref{fig:hk}; the right two panels use linear scales. Arrows mark seven H$\alpha$ and three Li~{\sc i} measurements outside the plotted ranges. Active giants show Ca~{\sc ii} emission cores, deeper H$\alpha$ absorption and core filling, and occasionally stronger Li~{\sc i} absorption.}
\label{fig:twin_metrics}
\end{figure*}

Comparisons with observed FEROS twins give similar results (Figure~\ref{fig:twin_metrics}). Among $136$ X-ray giants with matched twins, $80\%$ of close binaries and $74\%$ of magnetic-strip giants show Ca~{\sc ii}~H\&K excess, compared with $6\%$ of $47$ quiet--quiet pairs.

H$\alpha$ shows a more complicated response to magnetic activity (Figure~\ref{fig:twin_metrics}, middle). X-ray giants generally have {\it stronger} absorption than their quiet twins: the equivalent-width difference within $\pm1.5$~\AA\ is positive for $100/136$ pairs ($74\%$; $p=10^{-7}$). The median differences are $-15$~m\AA\ for close binaries and $+49$~m\AA\ for magnetic-strip giants, compared with $-1$~m\AA\ for quiet pairs.

The stronger absorption comes mainly from deeper inner wings ($124/136$ giants), even though the line cores are partly filled in ($133/136$; Figure~\ref{fig:pair}). Core filling increases with Ca~{\sc ii}~H\&K emission ($\rho=-0.69$) and $\Lx/L_{\rm bol}$ ($\rho=-0.61$), and is strongest among close binaries (median $-0.102$ vs. $-0.028$ for magnetic-strip giants). As a result, the net absorption excess decreases with X-ray activity ($\rho=-0.26$). This is consistent with chromospheric heating initially strengthening H$\alpha$ absorption, before stronger heating fills in the core \citep{CramMullan79,CramGiampapa87}. Nonthermal motions may also broaden the wings \citep{Cram1985}.

Li~{\sc i}~6708~\AA\ absorption is also stronger among X-ray giants (Figure~\ref{fig:twin_metrics}, right). The line is enhanced in $32\%$ of close binaries and $34\%$ of magnetic-strip giants, compared with only $6\%$ of quiet pairs. Unlike Ca~{\sc ii}, lithium is not a direct indicator of chromospheric activity. The stronger absorption may reflect higher lithium abundances in the photosphere \citep{Carlberg12}. While this could be associated with younger ages, the twin comparison already controls for temperature, gravity, and luminosity, and we find no significant difference in the mass offsets of Li-enhanced and other pairs. An excess of cool starspots can also strengthen the line at fixed abundance \citep{Hussain1997}. Equivalent widths alone cannot distinguish these explanations.

Some X-ray-undetected giants also show weak Ca~{\sc ii} emission (Figure~\ref{fig:hk}, right). Their excess correlates with higher X-ray upper limits (Spearman $\rho=0.41$, $p=5\times10^{-4}$), suggesting that some may be active below the eRASS1 detection limit. The prevalence of Ca~{\sc ii} emission and its correlation with $\Lx/L_{\rm bol}$ support a magnetic origin for most X-ray emission from these giants.

\section{Discussion}\label{sec:discussion}

\subsection{Two ways to get active}\label{subsec:two_routes}

\begin{figure}
\centering
\includegraphics[width=0.99\columnwidth]{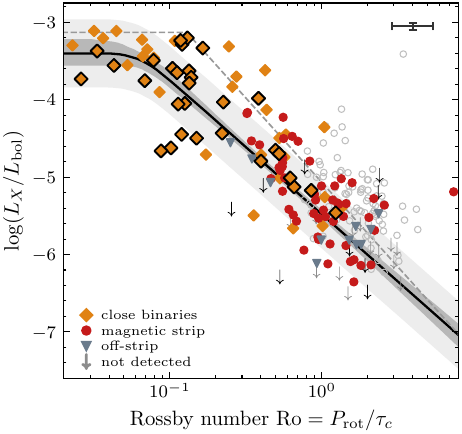}
\caption{Rotation-activity relation for X-ray giants. Symbols with black outlines use rotation periods from circular binaries or TESS spot modulation. Other symbols use FEROS $v\sin i$, corrected for random inclinations. Arrows mark 90\% upper limits for undetected giants. Gray open circles are detected giants with unresolved $v\sin i<3~\kms$, which are excluded from the fit. The black line and bands show the fitted relation for giants (see text). The dashed line is the main-sequence relation of \citet{Wright11}. The error bar (top right) shows the median uncertainties in $\log{\rm Ro}$ ($0.13$~dex, from the turnover time) and in $\log(L_X/L_{\rm bol})$ ($0.05$~dex, from photon counts).}\label{fig:rotation}
\end{figure}

Our results favor magnetically heated coronae as the origin of most X-ray emission from red giants. The Ca~{\sc ii}~H\&K emission provides an independent signature of magnetic activity (Figure~\ref{fig:hk}), and the rotation measurements point to two ways of sustaining the dynamo: tidal synchronization in close binaries and rotation retained from the main sequence in effectively single giants. 
Figure~\ref{fig:rotation} brings these populations together in a rotation-activity diagram, comparing the Rossby number to $L_X/L_{\rm bol}$. Most close binaries with measured rotation periods ($23/39$, vetted) have ${\rm Ro}<0.3$, near the saturated regime, whereas magnetic-strip giants generally lie at ${\rm Ro}\sim1$--$3$, where activity declines with increasing Rossby number. Fitting a saturated power law to the $147$ giants with resolved $v\sin i$ or measured periods ($124$ detected; Appendix~\ref{app:rotfit}) gives a saturated level $\log R_X=-3.40\pm0.17$, a slope of $1.74\pm0.13$, a knee at ${\rm Ro}=0.06$ ($0.05$--$0.09$), and an intrinsic scatter of $0.44$~dex. 
{The fitted saturation level is slightly below the main-sequence value \citep{Wright11}. Including giants with unresolved rotation leaves this level nearly unchanged but brings the two relations into closer agreement at ${\rm Ro}=1$ (Appendix~\ref{app:rotfit}).}

For effectively single giants, whether the rotation inherited from the main sequence produces detectable X-rays also depends on evolutionary state. The ``magnetic strips'' predicted by \citet{Charbonnel17} arise when changes in stellar radius and convective turnover time lower the Rossby number, particularly near the base of the RGB and during core-He burning. These are also the phases where \citet{Auriere15} detected magnetic fields in single giants. Our census shows that X-ray activity in these strips is concentrated among descendants of stars above the Kraft break, which avoided strong main-sequence magnetic braking (Figure~\ref{fig:singles}b). Even these giants must rotate more slowly than MIST models without post-main-sequence braking predict: reproducing the observed number of detections requires $s=0.28$ (Section~\ref{subsec:single_model}).

The rise in X-ray activity among core-He-burning giants near $2~\Msun$ (Figure~\ref{fig:singles}b) can be understood from the different evolutionary paths of stars that ignite helium with and without a flash (Figure~\ref{fig:tracks}). 
{Halfway through core-He burning, the $1.8$ and $2.4~\Msun$ MIST models retain $19\%$ and $16\%$, respectively, of the surface specific angular momentum ($j_{\rm surf}=Rv_{\rm surf}$) they had at the base of the RGB \citep{Dotter26}. The more massive star starts the RGB with higher $j_{\rm surf}$ and burns helium at a smaller radius. Both give it a shorter rotation period ($P_{\rm rot}=2\pi R^2/j_{\rm surf}$). Its convective turnover time is also $12\%$ longer \citep{Charbonnel17}. 
 Together, these differences give it a Rossby number $1.6\times$ smaller and a predicted X-ray luminosity $0.5$~dex higher (Equation~\ref{eq:wright}).}

\begin{figure}
\centering
\includegraphics[width=0.8\columnwidth]{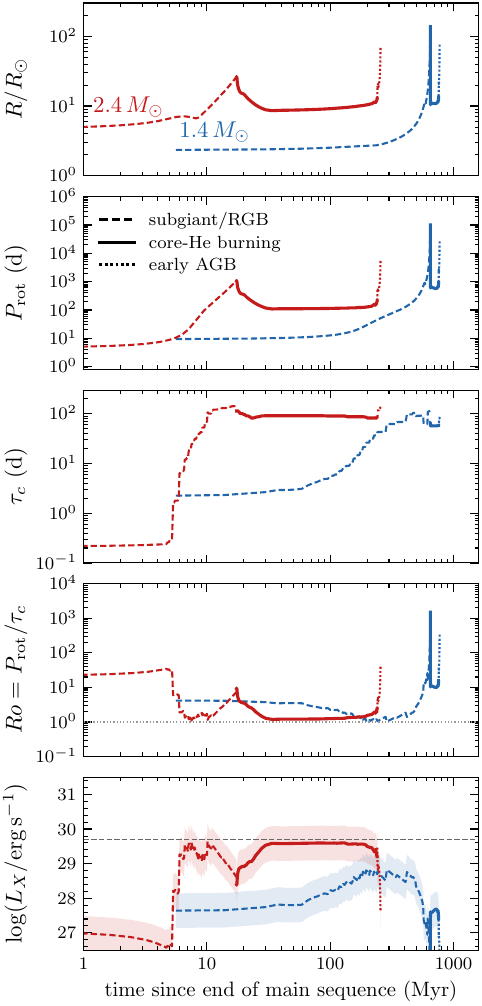}
\caption{Evolution of $1.4$ (blue) and $2.4~\Msun$ (red) stars after the main sequence, using rotating MIST~II tracks at solar metallicity. From top to bottom: stellar radius, surface rotation period, convective turnover time, Rossby number, and predicted X-ray luminosity from our rotation--activity model. We scale the MIST rotation velocities by our fitted factor $s=0.28$ and obtain turnover times from \citet{Charbonnel17}. Dashed, solid, and dotted curves mark the subgiant/RGB, core-He-burning, and early-AGB phases, respectively. Shaded bands show $0.5$~dex intrinsic scatter, and the dashed horizontal line marks $L_X=5\times10^{29}~\ergs$. 
The $2.4~\Msun$ star retains a low enough Ro to sustain activity throughout core-He burning. The $1.4~\Msun$ star is most active during first ascent, before its large expansion to the tip of the RGB.
}\label{fig:rothist}
\end{figure}

Figure~\ref{fig:rothist} illustrates this evolution for $1.4$ and $2.4~\Msun$ stars. As each star expands during first ascent, its surface rotation slows and $P_{\rm rot}$ increases. At the same time, its convective envelope deepens and the turnover time $\tau_c$ increases. Where $\tau_c$ grows faster than $P_{\rm rot}$, the Rossby number (Ro) decreases and the rotation--activity relation predicts {\it stronger emission}. Thus, a giant can become more active while its rotation slows, as long as Ro remains small. The $1.4~\Msun$ star is most active during this phase. Its subsequent expansion near the tip of the RGB greatly increases $P_{\rm rot}$. Although contraction after helium ignition shortens the period again, the star remains a slow rotator during core-He burning, with a typical $P_{\rm rot}\approx600$~d and ${\rm Ro}\approx10$. Its predicted X-ray luminosity consequently falls.

The $2.4~\Msun$ star avoids the large RGB-tip expansion and retains a shorter rotation period during core-He burning, typically $\approx120$~d. Its convective turnover time remains long, $\approx90$~d, keeping ${\rm Ro}\approx1.3$ through most of this $\approx220$~Myr phase. The resulting luminosity stays near $\log(\Lx/\ergs)\approx29.6$. Although this central prediction lies just below our detection threshold, the model assigns a distribution of luminosities at each Rossby number. With a typical $0.5$~dex scatter in the model relation (shaded band in Figure \ref{fig:rothist}), a central luminosity of $10^{29.6}~\ergs$ gives roughly a $40\%$ probability of exceeding $5\times10^{29}~\ergs$. This active phase is also quite long, causing core-He-burning stars to contribute substantially to the detected population.

The difference in activity between {low- and high-mass} core-He-burning stars (separated by $M\sim1.8~\Msun$) could be further amplified by stellar winds. Lower-mass stars that ignite helium degenerately reach much larger radii and higher luminosities near the RGB tip (Figure~\ref{fig:rothist}, top), where wind mass loss is also strongest \citep{Reimers75}.
{Asteroseismic comparisons of RGB and core-He-burning stars show measurable mass loss during first ascent \citep{Miglio12,Howell2022}.\footnote{Recent estimates of integrated RGB mass loss range from $\approx0$ to $0.06~\Msun$ for near-solar-metallicity giants \citep{Handberg17,Li25,Howell2026} and are $\approx0.1~\Msun$ for metal-poor, $\alpha$-rich field giants \citep{Miglio21,Brogaard24}.} Winds and magnetic braking could thus slow these stars further relative to more massive giants that avoid the extended RGB tip, sharpening the activity transition near $2~\Msun$.}

\subsection{The rotation--activity relation of giants}\label{subsec:dynamo}

{Giants and main-sequence stars follow similar rotation--activity relations when expressed in terms of Rossby number (Figure~\ref{fig:rotation}; \citealt{Wang20}), but not when expressed in terms of rotation period alone \citep{Reiners14,Wang20}.
Our fitted relation has a slightly lower saturation level than that of main-sequence stars ($\approx0.3$~dex; $1.6\sigma$) and a shallower slope \citep{Wright11}, although the latter is sensitive to how we treat giants with unresolved rotation (Appendix~\ref{app:rotfit}). Even the fastest-rotating single G giants in \citet{Gondoin05} remained below the main-sequence saturation level. For G and K giants in binaries, \citet{Gondoin07} also found that the X-ray surface flux depends on surface gravity as well as rotation.

The location of the knee in Figure~\ref{fig:rotation} depends on the adopted convective turnover times. While \citet{Wright11} use empirical turnover times for main-sequence stars (see also \citealt{See25} for a different prescription), we use model values evaluated at half the convective envelope mass \citep{Charbonnel17}. Reducing our turnover times by a factor of $\approx1.6$ could account for the binary offset $\delta$ in the unsaturated regime (Section~\ref{subsec:close}), while a factor of $\approx2$ would bring the knee into agreement with the main-sequence value. Both factors are plausible given the uncertainties in turnover times \citep{Lehtinen20}. Indeed, \citet{Lehtinen20} find a common unsaturated Ca~{\sc ii}~H\&K rotation--activity relation for giants and dwarfs when using model turnover times for both. A uniform rescaling of the turnover times cannot, however, explain the lower fitted X-ray saturation level. If this difference is physical, it may reflect the low surface gravity of giants, which can reduce coronal density and emission measure \citep{Gondoin07}, or magnetic flux trapped in their deep convective envelopes \citep{Holzwarth01}.}

Binarity may also affect the dynamo. Tidally locked giants show stronger Ca~{\sc ii}~H\&K emission than single giants with similar rotation periods \citep{Gehan22}. {If this enhancement extends to X-rays, calibrating $\delta$ on synchronized binaries may overpredict the activity of single giants at a given Rossby number.} Part of the low rotation scale ($s=0.28$; Section~\ref{subsec:single_model}) could then reflect weaker dynamos in single giants instead of extra spin-down.

\subsection{Why are some low-mass giants X-ray active?}\label{subsec:floor_origin}

The off-strip giants are the main exceptions to the single-star rotation model: they emit X-rays in regions of the CMD where the model predicts almost no activity (Figure~\ref{fig:fmcmd}). Inverting the rotation--activity relation at their observed $\Lx/L_{\rm bol}$ gives the equatorial velocities needed to explain their emission, $v=6$--$19~\kms$. The four off-strip giants with FEROS rotation measurements have $v\sin i=4.0,6.0,8.2$, and $10.0~\kms$, 
higher than typical for giants of the same luminosity. Thus, rotation could explain their X-rays, but the source of that rotation remains uncertain.

Their evolutionary states provide a clue. Among effectively single giants with $M<1.35~\Msun$ at comparable luminosities, core-He-burning stars are detected slightly more often than first-ascent giants: $1.5\%$ ($6/393$) versus $0.5\%$ ($4/774$), although the difference is not statistically significant ($p=0.08$). \citet{Gaulme20} found a similar excess of active low-mass clump stars in \emph{Kepler} data \citep[see also][]{gehan2025}. If real, this would suggest that some giants acquire additional angular momentum, or retain more than expected, before reaching the red clump. One possibility is engulfment of a planet or low-mass stellar companion near the RGB tip \citep{Privitera16,Tayar15,Dhanpal2025} or earlier on the RGB \citep{Carlberg09}. Another is a merger with a helium white dwarf \citep{Rui2024}. Most ($10/16$) of the off-strip giants show no evidence of a surviving companion, consistent with this scenario.

We test whether planet engulfment could supply this angular momentum by first estimating how massive a planet must be to spin each red-clump giant up to its required velocity. We assume that the convective envelope absorbs the planet's orbital angular momentum from an initial separation of $0.3$--$1$~au and then rotates as a solid body, with moment of inertia $kM_{\rm env}R^2$. 
For $k=0.1$ and no subsequent angular momentum loss, this requires planets of $\approx0.7$--$4~M_{\rm J}$. Including angular momentum loss through the adopted wind prescription, with $0.1~\Msun$ lost from the envelope, raises the required masses to $\approx2$--$11~M_{\rm J}$.
These estimates are broadly consistent with previous engulfment calculations \citep{Privitera16}. 

A brown dwarf or low-mass star could also supply the required angular momentum. Under the same envelope assumptions, a $30~M_{\rm J}$ companion or a $0.1~\Msun$ star would typically need to leave only $\approx7\%$ or $\approx2\%$ of its initial orbital angular momentum in the envelope. The observed rotation therefore allows more massive companions if substantial angular momentum is lost during the interaction or subsequent evolution.  Here, we focus on {whether planet engulfment can explain} both the inferred rotation and the number of detected giants.

To test whether planet engulfments are common enough, we adopt the giant-planet distribution of \citet{Cumming08}, normalized to an occurrence rate of $10.5\%$ for planets of 0.3--10~$M_{\rm J}$ with periods of 2--2000~d (see also \citealt{Fulton21,VanZandt2026,Blunt2026}). We consider only planets close enough to have been engulfed and convert the resulting spin-up to $\Lx$ using our rotation--activity relation.
For $k=0.1$, this predicts $\approx7$--$10$ detections among the off-strip giants, almost all in the red clump, compared with $16$ observed ($10$ in the clump).
Planet engulfment could therefore explain many of the X-ray-active red-clump giants without close companions.

Metallicity can help distinguish planetary engulfment from stellar interactions. Giant planets are more common around metal-rich stars (including giants), with occurrence scaling as $10^{\beta[{\rm Fe/H}]}$ and $\beta\approx1.2$--$2$ \citep{FischerValenti05,Johnson2010,Reffert2015}, whereas close binaries are more common at low metallicity \citep{Moe19}. Only $6$ of the off-strip giants have \emph{Gaia} GSP-Spec metallicities. Because GSP-Spec metallicities depend on line broadening, we compare each detection with undetected off-strip giants of similar broadening and luminosity. The detections have a median $[{\rm M/H}]=-0.21$, similar to these controls ($-0.18$). Some of the off-strip giants may also be unrecognized binaries: \emph{Gaia} DR3 5351244000600636160 has a \emph{Hipparcos}--\emph{Gaia} acceleration and rotates more slowly than its X-ray luminosity suggests. The X-ray-brightest of the off-strip giants, \emph{Gaia} DR3 5652738197799893760, is photometrically variable. In TESS, its daily-averaged brightness varies with an rms of $3.3$~ppt, compared with a median of $0.2$~ppt (maximum $0.5$~ppt) for the $78$ undetected off-strip giants of similar brightness. Starspots or a close companion could cause this variability, but its two 27-day TESS sectors are too short to measure a rotation or orbital period. Planet engulfment, stellar mergers, and unresolved companions therefore remain possible explanations for individual off-strip giants.

\subsection{Comparison to previous work}\label{subsec:comparison}

X-ray emission from red giants has been studied for decades, but usually one subpopulation or one empirical trend at a time, and often in small or X-ray-selected samples. Our census instead measures X-ray emission or a detection limit for every giant in a volume-limited {\it Gaia} sample, and combines it with astrometry, radial velocities, light curves, and high-resolution spectra. 
This allows us to characterize the X-ray giant population uniformly by identifying the different mechanisms that make giants X-ray active and measuring how common each one is.

Our results build on trends found in earlier X-ray studies. In a volume-limited ROSAT sample of 36 single giants within 35~pc, \citet{Schroeder98} found that coronal activity is common above $\approx1.3~\Msun$ and can persist through helium ignition, while \citet{Pizzolato00} found that X-ray luminosity increases across the Hertzsprung gap above $1.5~\Msun$ but declines at lower masses. We find the same mass dependence and resolve it into two thresholds (Section~\ref{subsec:singles}; Figure~\ref{fig:singles}b). First-ascent giants are frequently active above the Kraft break, where main-sequence stars retain their rotation, whereas core-He-burning giants are frequently active only above $\approx2~\Msun$, where they avoid the helium flash and the expansion at the RGB tip.

These results also help explain two longstanding observations. The low X-ray fraction of red-clump giants ($2.7\%$) does not mean that core-He burning suppresses activity. Rather, most clump stars are low-mass giants that passed through the extended RGB tip and likely lost substantial angular momentum, whereas more massive core-He-burning giants are frequently X-ray active (Figure~\ref{fig:singles}b). 
Similarly, the empirically identified ``coronal dividing line'' near spectral types K1--K3 \citep{LinskyHaisch79,Haisch1991}, including the sharp decline in X-ray emission near K1 among giants of $2.5$--$5~\Msun$ \citep{Gondoin99}, likely reflects the mass trends summarized here (Figure~\ref{fig:singles}): X-ray detections are concentrated toward the hotter regions populated by intermediate-mass giants (see also Figures~\ref{fig:cmdfrac} and~\ref{fig:tracks}).

\subsection{Contribution to the Galactic X-ray emission}\label{subsec:budget}

Close binaries are only $36\%$ of the X-ray giants above our threshold, so most nearby X-ray giants are effectively single giants powered by their own rotation. The detected close binaries have a space density of $n_X=(5.7\pm0.7)\times10^{-6}~{\rm pc^{-3}}$ above $L_X=5\times10^{29}~\ergs$, compared with $n_X\approx1.7\times10^{-5}~{\rm pc^{-3}}$ for all X-ray giants. Earlier estimates for RS~CVn systems are higher, $10^{-5}$--$4.5\times10^{-4}~{\rm pc^{-3}}$ \citep{Fleming89,Ottmann92}, but they include subgiant primaries and use different luminosity limits and energy bands. Close binaries nevertheless dominate the integrated emission. Weighting each detection as for $n_X$ and adding the emission below our threshold, X-ray giants emit $\approx1.5\times10^{27}~\ergs~\Msun^{-1}$ in 0.2--2.3~keV, for a local stellar density of $0.04~\Msun~{\rm pc^{-3}}$. Two thirds of this comes from close binaries, consistent with giants dominating the eROSITA stellar X-ray luminosity function at high luminosities \citep{Locatelli25}.

Integrating the volume luminosity functions derived by \citet{Locatelli25}, giants make up $\approx4\%$ of local stars with $\Lx>10^{29}~\ergs$ and supply $\approx10\%$ of their 0.2--2.3~keV emission. Above $10^{30}~\ergs$, these shares rise to $\approx12\%$ and $\approx17\%$. 

Giants contribute little to the harder Galactic X-ray emission. Extending the eRASS1 2--5~keV fluxes of the close binaries with a $kT\approx1.5$--$2$~keV plasma gives $\approx3\times10^{26}~\ergs~\Msun^{-1}$ in 2--10~keV. This is $\approx15\%$ of the $(2.0\pm0.8)\times10^{27}~\ergs~\Msun^{-1}$ measured for local coronally active binaries \citep{Sazonov06}, $\approx3\%$ of the $(1.08\pm0.16)\times10^{28}~\ergs~\Msun^{-1}$ found for all active stars and binaries with hard X-ray emission \citep{Warwick14}, and $\approx10\%$ of the Galactic ridge X-ray emission per unit stellar mass \citep{RevnivtsevMolkov12}. Above 6~keV, the cool coronae of giants supply only a few percent of the ridge emission. Instead, the hard Galactic ridge emission and its 6.7~keV iron line likely arise from a mix of accreting white dwarfs and coronally active stars and binaries \citep{Revnivtsev09,Warwick14}. \citet{Bao26} attributed $\approx20\%$ of the 2--10~keV ridge continuum and $\approx40\%$ of its iron line to accretion-powered binaries associated with late-type giants. These systems are brighter ($L_X\approx10^{31}$--$10^{33}~\ergs$) and hotter ($kT$ up to $\approx6$~keV) than the coronal giants in our census, the brightest of which reaches $3\times10^{31}~\ergs$. 
Giants therefore contribute to the hard ridge emission mainly via accretion onto stellar companions.

\subsection{Could some X-ray giants be accreting binaries?}\label{subsec:accretion}

Accretion of a giant's wind onto a compact companion could also produce X-rays. 
In symbiotic stars a main-sequence or white dwarf companion accretes from a red giant, and in symbiotic X-ray binaries (SyXBs) a neutron star accretes \citep{Luna13,Mukai17,Yungelson19}. Classified SyXBs are typically brighter ($L_X\sim10^{32}$--$10^{36}~\ergs$) than our brightest detection ($3\times10^{31}~\ergs$) \citep{Yungelson19}. They are also rare, with $\approx100$--$1{,}000$ expected in the Galaxy, compared with $\approx1{,}200$--$15{,}000$ symbiotic systems with white dwarfs \citep{Lu12,Lu06}. None of our $4{,}431$ giants is a known symbiotic star, X-ray binary, or cataclysmic variable in the literature \citep{Belczynski00,Ritter03,Akras19,Avakyan23,Merc26}.

Weak accretion onto a white dwarf is harder to exclude from the X-ray properties alone. Assuming Bondi--Hoyle--Lyttleton wind accretion \citep{BondiHoyle44}, we estimate
\begin{equation}
\dot M_{\rm acc}\approx\dot M_{\rm w}\frac{(GM_{\rm WD})^2}{a^2v_{\rm w}v_{\rm rel}^3},\qquad
L_{\rm acc}=\frac{GM_{\rm WD}\dot M_{\rm acc}}{R_{\rm WD}},
\label{eq:bhl}
\end{equation}
where $a$ is the separation, $\dot M_{\rm w}$ and $v_{\rm w}$ are the giant's wind mass-loss rate and speed, and $v_{\rm rel}$ is the relative velocity, accounting for orbital motion. For a red-clump giant ($50~L_\odot$, $11~R_\odot$, $1.5~\Msun$) with $\dot M_{\rm w}=(3$--$7)\times10^{-11}~\Msun~{\rm yr^{-1}}$ \citep[Reimers efficiency $\eta=0.2$--$0.5$;][]{Reimers75}, wind speeds of 30--60~$\kms$, and a $0.6~\Msun$ white dwarf, we obtain $L_{\rm acc}\approx10^{30.3}$--$10^{31.4}~\ergs$ at 1~au, $10^{29.1}$--$10^{30.5}~\ergs$ at 5~au, and $10^{28.5}$--$10^{30.0}~\ergs$ at 10~au. These are upper limits on the X-ray luminosity for the assumed wind, since not all accretion energy emerges in X-rays. A white dwarf within a few au could therefore exceed our threshold without showing the optical emission lines of a symbiotic star \citep{Mukai16}. The estimate also neglects enhanced mass transfer from extended chromospheres, which may be important for giants near the RGB tip or on the AGB \citep{Bhattacharjee2026}.

Most detections, however, are consistent with magnetic activity.
The X-rays correlate with the giant's Ca~{\sc ii}~H\&K emission and H$\alpha$ core filling (Section~\ref{subsec:spectra_results}), and their incidence follows the rotation--activity model (Section~\ref{subsec:single_model}). Accreting white dwarfs at a few au might also produce {\it Gaia} binary signatures, but we find only $39$ detections among giants with evidence for wide companions, compared with $30.3$ predicted from single-star activity ($p=0.07$), an excess of $\approx9$.

Two eRASS1-detected giants have reported hot white dwarf companions \citep{Holberg13}. HD~18131 is a close binary in our sample, with a white dwarf detected in the extreme ultraviolet \citep{Holberg13} and a strong GALEX far-ultraviolet excess \citep{Bianchi17}. The second source is a barium giant HD~165141 that falls just outside our flux-limited sample because of its X-ray sensitivity limit. It has a reported $35{,}000$~K white dwarf companion in a $\approx14$~yr orbit ($P\approx5200$~d; \citealt{Fekel93WD}), implying $a\approx8$--$9$~au for a total mass of 2--4~$\Msun$. Equation~\ref{eq:bhl} then gives $L_{\rm acc}\approx10^{28.6}$--$10^{30.3}~\ergs$, below its observed $L_X=1.5\times10^{31}~\ergs$. X-ray spectroscopy could test for the hotter plasma expected from accretion \citep{Mukai17}.

A third candidate is HR~CMa, a binary with a long orbital period from {\it Gaia} in our flux-limited sample with $L_X\approx2.5\times10^{30}~\ergs$ and well-known {barium} enrichment (G9III:Ba3.5; \citealt{Merle2024}, \citealt{Dimoff2024}). Its FEROS spectrum shows strong Ba~{\sc ii} and Y~{\sc ii} lines, and its nearly circular {\it Gaia} orbit ($P_{\rm orb}=465$~d, $e=0.05$) points to past mass transfer from a former AGB companion, now likely a white dwarf \citep[e.g.,][]{Yamaguchi2026}. Such systems are rare in our sample. Among the 171 X-ray giants whose spectra are neither composite nor rotationally broadened, HR~CMa is the only one with enhanced Ba~{\sc ii} and Y~{\sc ii} lines relative to giants of similar temperature and metallicity. A 1D LTE abundance analysis with Korg \citep{Wheeler2023} and MARCS model atmospheres \citep{Gustafsson2008} gives [Ba/Fe]~$\approx+1.7$--$1.8$ from two Ba~{\sc ii} lines and [Y/Fe]~$\approx+1.3$ for HR~CMa. The other 135 X-ray giants with well-measured lines show no s-process enhancement relative to undetected giants (median difference in the mean of [Ba/Fe] and [Y/Fe] of $-0.04$~dex).

\subsection{Limitations and future work}\label{subsec:limitations}

Our mass thresholds rely on masses and evolutionary phases inferred from CMD positions, isochrones, and age priors. First-ascent and core-He-burning giants overlap near the red clump, so we exclude the $361$ giants with $0.2<P_{\rm CHeB}<0.6$ from the phase-resolved fractions in Figure~\ref{fig:singles}b. Asteroseismic masses support the overall mass dependence, but seismic phase classifications are unavailable for most of these stars. Such classifications would test whether activity changes as sharply at helium ignition as the models suggest.

The inferred spin-down of single giants depends on the rotation model. We calculate convective turnover times at half the envelope mass; using their maximum instead shifts the Rossby number by $\approx0.31$~dex on average and lowers the fitted rotation scaling from $s=0.28$ to $0.19$, but gives a worse fit ($\Delta\ln\mathcal{L}=-21$; Appendix~\ref{app:model}). The scale also depends on MIST's assumed initial rotation ($v/v_{\rm crit}=0.4$). However, A-type stars of 1.6--2.4~$\Msun$ near the end of the main sequence typically rotate at $\approx180~\kms$ \citep{zorec2012}, consistent with the $174$--$180~\kms$ predicted by MIST~II. A much larger LAMOST sample shows the same slow decline late in the main sequence~\citep{SunChiappini24}.

Individual A stars scatter about this value with a dispersion of $\approx65~\kms$ \citep{zorec2012}, while MIST gives every star of a given mass the same initial rotation. We test this by multiplying each model's velocity by a random factor $f$ drawn from a log-normal distribution with $\log_{10}f\sim\mathcal{N}(0,0.13^2)$.
This changes the fitted scale only from $s=0.28$ to $0.27$. Wider distributions ($0.22$--$0.30$~dex) or a $20$--$30\%$ population of slow rotators give $s=0.24$--$0.26$. 
Extra spin-down is therefore required regardless of the spread in main-sequence rotation rates.

The extra spin-down therefore appears to occur early in post-main-sequence evolution. Fitting the evolutionary phases separately gives $s=0.23$ for subgiants and $0.25$ for core-He-burning giants (Appendix~\ref{app:model}). FEROS measurements of $\approx2~\Msun$ core-He-burning giants also imply $s\lesssim0.36$, regardless of X-ray detection. Mass loss through Reimers winds alone cannot explain the extra spin-down: MIST already includes Reimers winds \citep{Choi16}, which remove $\lesssim2\%$ of the envelope angular momentum before the phases where most single giants are detected. 
{Previous studies found similar discrepancies \citep{Gray82,SchrijverPols93,Ceillier17}, possibly due to stronger magnetic braking \citep{Gray89,SchrijverPols93} or differential rotation within the convective envelope \citep{Gray82,KissinThompson15}. Models of subgiants predict substantial magnetic braking as their convective envelopes deepen, particularly near the Kraft break where rotation is high as they come off the main sequence \citep{vansaders2013}. For $2$--$3~\Msun$ core-He-burning giants, \citet{Tayar2018} likewise find that substantial angular momentum loss is needed to explain the observed core and surface rotation rates, with some evidence for differential rotation in the envelope.}

The sample is incomplete for bright giants. The $G>5$ cut, made to avoid optical loading, removes the brightest giants: at least $428$ giants within 200~pc ($9\%$), including all $107$ with $M_G<-1.5$ and $52\%$ of those with $-1.5\leq M_G<-0.5$. Our census therefore contains almost no upper-RGB or AGB stars. 

\section{Conclusions}\label{sec:conclusions}

As main-sequence stars evolve onto the giant branch, they are expected to spin down and suppress any X-ray activity, yet all-sky surveys reveal a substantial population of X-ray-emitting red giants. Earlier studies typically examined these stars one subpopulation at a time, often in small or heterogeneously selected samples. Here, we combine eRASS1 with {\it Gaia} DR3 to construct a homogeneous census of X-ray-emitting giants within 200~pc. Owing to the simple selection function, our sample enables us to constrain the {\it intrinsic} properties of the X-ray giant population. Our main results are:

\begin{enumerate}
    \item {\it X-ray luminosity function:} $4.7\%$ of giants are detected above $L_X=5\times10^{29}~\ergs$ (Figure~\ref{fig:lf}). Correcting for the survey sensitivity, we infer that $7.5\pm0.4\%$ of giants have $\Lx>10^{29}~\ergs$. The preferred log-normal model is centered at $\log(\Lx/\ergs)=29.57$ and $0.80$~dex wide (Figure~\ref{fig:xlf}). X-ray giants have a local space density of $n_X\approx1.7\times10^{-5}~{\rm pc^{-3}}$ above $L_X=5\times10^{29}~\ergs$.    

    \item {\it X-ray fraction across the CMD:} X-ray activity is enhanced along the blue strip of the giant branch: hot giants ($T_{\rm eff}\geq5000$~K) are detected $\approx2.8\times$ as often as cool giants ($8.4\%$ vs. $3.0\%$). Red-clump giants are detected about half as often as other giants ($2.7\%$ vs. $5.2\%$). In the faint, red region beyond the lower RGB, the X-ray-detected fraction is highest, and all are close binaries (Figure~\ref{fig:cmdfrac}).

    \item {\it X-ray populations:} We classify every giant (detected or not) into three populations (Figure~\ref{fig:populations}a). In each population, most X-ray giants show Ca~{\sc ii}~H\&K emission, supporting a magnetic origin for their X-rays (Figure~\ref{fig:hk}).
    \begin{enumerate}
    
        \item {\it Close binaries} are the most X-ray-active giants. They account for $36\%$ of X-ray detections, despite only a small fraction of giants having close companions. Among all close binaries, $39.5\%$ are detected in X-rays, by far the highest among any class. They also dominate at high X-ray luminosities, accounting for $45/53$ detections at $L_X \geq 3\times10^{30}~\ergs$ (Figure \ref{fig:lf}). Their strong activity is driven by tidal synchronization, which keeps the giant rotating rapidly as it expands. Consistent with this picture, detected short-period binaries tend to have circular orbits and synchronized rotation (Figure~\ref{fig:close}).
    
        \item {\it Magnetic-strip giants} are effectively single giants whose mass and evolutionary state give them low enough Rossby numbers (${\rm Ro}=P_{\rm rot}/\tau_c$) for detectable X-ray emission. They make up $55\%$ of the X-ray giants. We find that their activity comes from two groups of stars (Figures~\ref{fig:tracks} and~\ref{fig:singles}). The first are first-ascent giants just above the Kraft break (1.35--1.6~$\Msun$), of which $15.2\%$ are detected, compared with only $0.4\%$ below it. Their progenitors avoided strong magnetic braking on the main sequence, and the giants still retain part of that rotation. The second are core-He-burning giants above $2~\Msun$, of which $24.7\%$ are detected in X-rays. These stars ignite helium without a flash: they begin the giant phase with more angular momentum and never expand to the large radii that lower-mass giants reach at the RGB tip, so they reach core-He burning smaller and rotating faster (Figure~\ref{fig:rothist}).
    
        \item {\it Off-strip giants} are low-mass, effectively single giants that our model predicts should be X-ray faint. Yet $16$ are detected, including $10$ in the red-clump region (Figure~\ref{fig:fmcmd}). Their CMD positions suggest that some may have been spun up near the tip of the RGB. Engulfing a giant planet could provide enough angular momentum, and the estimated engulfment rate is consistent with the number of detections.  Stellar mergers or undetected companions may also explain some cases (Section~\ref{subsec:floor_origin}).
    
    \end{enumerate}

    \item \textit{Rotation--activity relation:} Giants follow a saturated rotation--activity relation (Figure~\ref{fig:rotation}), with a fitted saturation level of $\log(L_X/L_{\rm bol})=-3.40\pm0.17$ and a slope of $1.74\pm0.13$ above the knee.  The relation broadly agrees with that of main-sequence stars, suggesting that similar convection-driven dynamos operate in both giants and main-sequence stars \citep{Lehtinen20}.
    
    \item {\it Contribution to the Galactic X-ray emission:} X-ray giants emit $\approx1.5\times10^{27}~\ergs~\Msun^{-1}$ in the 0.2--2.3~keV band, two thirds of it from close binaries. At 2--10~keV they supply only $\approx15\%$ of the emission from local coronally active binaries and $\approx10\%$ of the Galactic ridge X-ray emission (Section~\ref{subsec:budget}).

\end{enumerate}

Together, these results show that most X-ray giants become active in one of two ways: a close companion keeps the giant rapidly rotating through tides, or the giant inherits enough rotation from an intermediate-mass progenitor to drive magnetic activity when its convective turnover time becomes long (Figure~\ref{fig:rotation}). Asteroseismic evolutionary phases, spectropolarimetric magnetic field measurements, and multi-epoch radial velocities of the apparently single X-ray giants would test and refine the picture presented here. The catalog provides a homogeneous sample for these follow-up observations and the clean selection function needed to interpret their results across the red giant population.

\section*{Acknowledgments}\label{acknowledgments}
C.S. acknowledges support from the Department of Energy Computational Science Graduate Fellowship. This material is based upon work supported by the U.S. Department of Energy, Office of Science, Office of Advanced Scientific Computing Research, under Award Number DE-SC0026073.

This work presents results from the European Space Agency (ESA) space mission {\it Gaia}. {\it Gaia} data are being processed by the {\it Gaia} Data Processing and Analysis Consortium (DPAC). Funding for the DPAC is provided by national institutions, in particular the institutions participating in the {\it Gaia} MultiLateral Agreement (MLA). The {\it Gaia} mission website is \url{https://www.cosmos.esa.int/Gaia}. The {\it Gaia} archive website is \url{https://archives.esac.esa.int/Gaia}.

This work is based on data from eROSITA, the soft X-ray instrument aboard SRG, a joint Russian-German science mission supported by the Russian Space Agency (Roskosmos), in the interests of the Russian Academy of Sciences represented by its Space Research Institute (IKI), and the Deutsches Zentrum f\"ur Luft- und Raumfahrt (DLR). The SRG spacecraft was built by Lavochkin Association (NPOL) and its subcontractors, and is operated by NPOL with support from the Max Planck Institute for Extraterrestrial Physics (MPE). The development and construction of the eROSITA X-ray instrument was led by MPE, with contributions from the Dr. Karl Remeis Observatory Bamberg \& ECAP (Fau Erlangen-Nuernberg), the University of Hamburg Observatory, the Leibniz Institute for Astrophysics Potsdam (AIP), and the Institute for Astronomy and Astrophysics of the University of T\"ubingen, with the support of DLR and the Max Planck Society. The Argelander Institute for Astronomy of the University of Bonn and the Ludwig Maximilians Universit\"at Munich also participated in the science preparation for eROSITA.

Based on observations collected at the European Southern Observatory under ESO programme 116.29G9.001.
This paper includes data collected with the TESS mission, obtained from the MAST data archive at the Space Telescope Science Institute (STScI). Funding for US Institutions for the TESS mission is provided by the NASA Explorer Program. STScI is operated by the Association of Universities for Research in Astronomy, Inc., under NASA contract NAS5--26555.

\facilities{Gaia, eROSITA, FEROS, TESS}

\software{This work made use of \texttt{OverCite} \citep{Shariat2026}, an in-editor citation tool for \LaTeX. {We also used} \texttt{astropy} \citep{astropy2013,astropy2018,astropy2022}, \texttt{astroquery} \citep{Ginsburg19}, \texttt{CERES} \citep{Brahm17}, \texttt{corner} \citep{ForemanMackey16}, \texttt{dustmaps} \citep{Green18}, \texttt{emcee} \citep{emcee}, \texttt{lightkurve} \citep{Lightkurve18}, \texttt{matplotlib} \citep{matplotlib}, \texttt{numpy} \citep{Harris20}, \texttt{pandas} \citep{McKinney10,PandasDev24}, \texttt{PyAstronomy} \citep{Czesla19}, \texttt{pyphot} \citep{Fouesneau26}, \texttt{pystellibs}, \texttt{pyvo} \citep{Graham14}, \texttt{SciencePlots} \citep{Garrett21}, \texttt{scipy} \citep{SciPy}, \texttt{SpectRes} \citep{Carnall17}, \texttt{statsmodels} \citep{Seabold10}.
OpenAI Codex was used to assist code development and figure preparation. The authors verified all results and accept responsibility for the intellectual integrity of the presented work.
}

\appendix

\section{Spectroscopic measurements}\label{app:spectra}

We reduce the FEROS spectra with CERES \citep{Brahm17} and combine the echelle orders using inverse-variance weighting. We shift them to the stellar rest frame using a BT-Settl template ($T_{\rm eff}=5000$~K, $\log g=2.5$) over 5140--5230~\AA\ \citep{Allard13}. We apply the same continuum normalization to the observed spectra and their templates. By default, CERES removes cosmic-ray spikes by setting normalized flux above $\approx1.5$ to unity, which can also clip strong Ca~{\sc ii}~H\&K emission. We restore these emission features using the blaze-corrected flux divided by the CERES continuum, restricting the correction to regions within 2~\AA\ of the Ca line centers where at least six consecutive pixels were clipped. 

\subsection{SED fits}\label{app:sed}

We fit the photometry of all $4{,}431$ giants in our sample for $T_{\rm eff}$ and radius $R$ using \texttt{emcee} \citep{emcee}. We adopt BaSeL spectra \citep{Lejeune97,Lejeune98} at solar metallicity ($Z=0.014$), with $\log g$ calculated assuming $1.2~\Msun$. We scale the model flux by $(R/d)^2$, using the \emph{Gaia} parallax for $d$, and apply the \citet{Cardelli89} extinction law ($R_V=3.1$) with $E(B-V)$ from \citet{Edenhofer24}, as in Section~\ref{subsec:parent}. Synthetic Vega magnitudes are calculated with \texttt{pyphot} \citep{Fouesneau26}; the likelihood uses the catalog photometric errors, with 0.02~mag added in quadrature. We adopt flat priors on $T_{\rm eff}$ (2800--7000~K) and $R$ (0.5--$250~R_\odot$). We fit only {\it Gaia} $G$, $G_{\rm BP}$, and $G_{\rm RP}$ photometry, since it is available for all giants. We flag $52$ giants with poor fits ($\chi^2>9$), generally caused by inconsistent {\it Gaia} photometry and large $G_{\rm BP}/G_{\rm RP}$ flux excesses indicative of blending. Of these, $46$ are in the flux-limited sample, including {one X-ray detection}.

We compare the SED fits with independent GALEX \citep{Bianchi17}, 2MASS \citep{Skrutskie06}, and AllWISE \citep{Cutri14} photometry. The near-infrared magnitudes agree with the models to within $\sim0.06$~mag on average, while the FUV fluxes of both X-ray-detected and undetected giants are $\approx100$ times higher than the photospheric predictions, consistent with chromospheric emission.

We note that the Gaia-derived temperatures are subject to systematic errors in the BaSeL colors and extinction. Adding 2MASS $J$, $H$, and $K_s$ photometry to the fits of the $2{,}580$ giants with at least two available bands changes $T_{\rm eff}$ by a median of $-64$~K ($-106$ to $-24$~K, 16th--84th percentiles). Since our analysis requires only $\sim100$~K precision {($\sim 0.06~\Msun$)}, we adopt the SED-fit temperatures.

\subsection{Rotational broadening}\label{app:vsini}

We measure $v\sin i$ by fitting two spectral regions: Mg~{\sc i}~b (5166.3--5175.0~\AA) and Ca~{\sc i}/Fe~{\sc i} (6161.1--6168.8~\AA). We use BT-Settl models \citep{Allard13} degraded to $R=48{,}000$, fixing $T_{\rm eff}$ and metallicity to their adopted values. 
We fit a grid in $v\sin i$, $\log g$, and radial--tangential macroturbulence \citep{Gray05}, allowing small continuum adjustments in each region. We adopt priors on $\log g$ from the SED radius and an assumed mass of $1.3\pm0.35~\Msun$, and on macroturbulence from \citet{HekkerMelendez07}. We take the weighted mean $v\sin i$ and its 16th--84th percentile range.
A weak penalty favors slower rotation when the line widths are unresolved. We obtain measurements for $279$ giants, and treat $v\sin i\lesssim3~\kms$ as unresolved rotation.

\begin{figure*}
\centering
\includegraphics[width=0.99\textwidth]{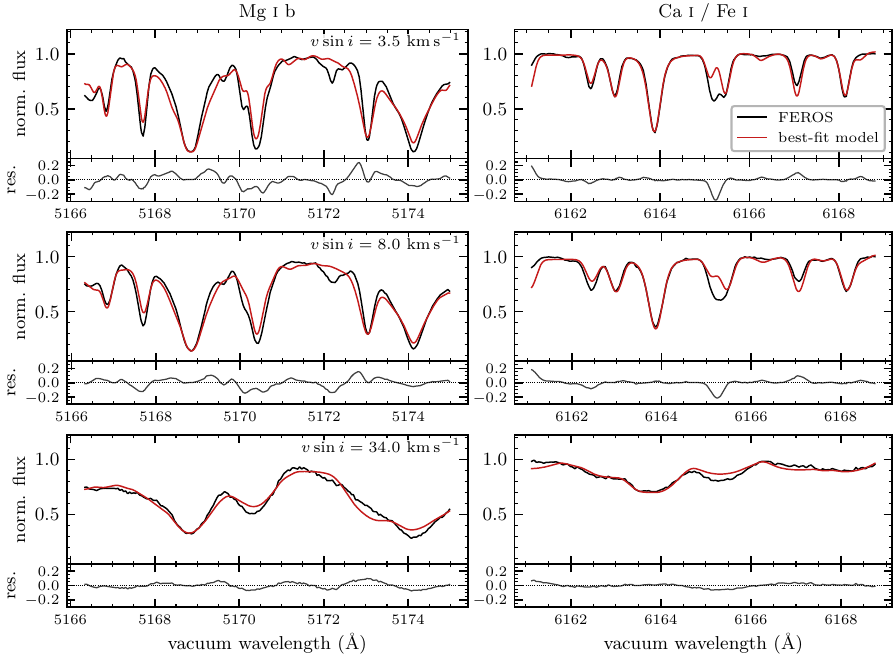}
\caption{Example rotational-broadening fits. FEROS spectra (black) and BT-Settl models (red) in the Mg~{\sc i}~b (left) and Ca~{\sc i}/Fe~{\sc i} (right) regions, with residuals below. From top to bottom: Gaia DR3 5736048503072993152 (Figure~\ref{fig:pair}), 3185880919107361024, and 6322546250349960064. The fixed-parameter fits give $v\sin i=3.5$, 8, and $34~\kms$, compared with $3.9$, $8.3$, and $32.8~\kms$ in the adopted fits.}
\label{fig:fits}
\end{figure*}

Figure~\ref{fig:fits} shows examples spanning slow ($v\sin i \approx3.5~\kms$) to rapid rotation ($v\sin i \approx34~\kms$). The fits match reasonably well, despite minor differences in the spectral lines.
As a check, we refit $v \sin i$ with fixed $\log g$ (from CMD) and macroturbulence (from \citealt{HekkerMelendez07}). Among the $71$ giants with resolved rotation in both methods, the median difference is $-0.5~\kms$, with a median absolute fractional difference of $10\%$. These methods provide consistent results within uncertainties, and we report the results from the first method throughout this work.

\subsection{Atmospheric parameters and iron abundances}\label{app:atm}

We derive atmospheric parameters and iron abundances from the 120 Fe~{\sc i} and 17 Fe~{\sc ii} lines of \citet{Tsantaki2013}, following \citet{Alves2015}. 
Of the 280 FEROS giants, we exclude $8$ SB2 spectra and $30$ stars with $v\sin i\geq10~\kms$, where blended lines give unreliable equivalent widths. This leaves $242$ giants.
Following ARES \citep{Sousa2007,Sousa2015}, we measure equivalent widths in the echelle order with the highest S/N, fitting a quadratic continuum within $\pm3$~\AA\ and Gaussian profiles to each line and its neighbors within $\pm1.5$~\AA. The continuum fit iteratively excludes pixels with noise below the continuum. We retain lines with equivalent widths of 5--150~m\AA\ and fractional uncertainties below 20\%, rejecting fits with centers displaced by more than 0.06~\AA\ or widths at the fitting limits.

We derive 1D LTE abundances using Korg \citep{Wheeler2023} and MARCS model atmospheres \citep{Gustafsson2008}. Following \citet{Alves2015}, we first fit $T_{\rm eff}$, $\log g$, microturbulence $\xi_t$, and [Fe/H] by requiring no trend in Fe~{\sc i} abundance with excitation potential or reduced equivalent width, agreement between Fe~{\sc i} and Fe~{\sc ii}, and consistency between the atmospheric metallicity and mean iron abundance. We adopt solar reference abundances of $A({\rm Fe\,I})=7.47$ and $A({\rm Fe\,II})=7.45$, calculated at solar parameters using the equivalent widths tabulated with the line list of \citet{Tsantaki2013}, and estimate parameter uncertainties from the line-to-line scatter.

For the $226$ giants passing our quality checks, spectroscopic temperatures exceed the SED values by a median of $+30$~K (scatter $43$~K), smaller than their median uncertainty of $46$~K. Spectroscopic gravities are higher than photometric gravities by $+0.18$~dex (scatter $0.10$~dex). We also compare with seismic gravities for $60$ giants with $\nu_{\rm max}$ measurements from \citet{Hon21}, using $g\propto\nu_{\rm max}T_{\rm eff}^{1/2}$ \citep{Brown91,Kjeldsen95} and $\nu_{\rm max,\odot}=3090~\mu{\rm Hz}$ \citep{Huber11}. Photometric gravities agree with the seismic values, with a median difference of $-0.02$~dex, whereas spectroscopic gravities are higher by $+0.19$~dex.

We therefore adopt the SED $T_{\rm eff}$ and photometric $\log g$, available for all giants, and derive [Fe/H] with these parameters fixed. We fit $\xi_t$ by removing the Fe~{\sc i} abundance trend with reduced equivalent width, iterate the atmospheric metallicity, and adopt the mean Fe~{\sc i} abundance after $3\sigma$ clipping. The uncertainty combines the line-to-line scatter divided by $\sqrt{N}$ with the sensitivity to $T_{\rm eff}$ (SED uncertainty and 50~K added in quadrature) and a 0.1~dex change in $\log g$. A typical giant has $102$ usable Fe~{\sc i} and $14$ Fe~{\sc ii} lines, giving an [Fe/H] uncertainty of $0.06$~dex. Allowing $T_{\rm eff}$ and $\log g$ to vary changes [Fe/H] by a median of $+0.03$~dex.

We assign quality A to $226$ giants with at least 60 Fe~{\sc i} lines, agreement between Fe~{\sc i} and Fe~{\sc ii} within 0.3~dex, and an excitation slope below 0.04~dex~eV$^{-1}$. The remaining $16$ giants are flagged as quality B in Table~\ref{tab:feros}. Their spectroscopic $T_{\rm eff}$ and $\log g$ show large scatter, so we report these parameters only for quality-A giants.

\begin{figure*}
\centering
\includegraphics[width=0.85\textwidth]{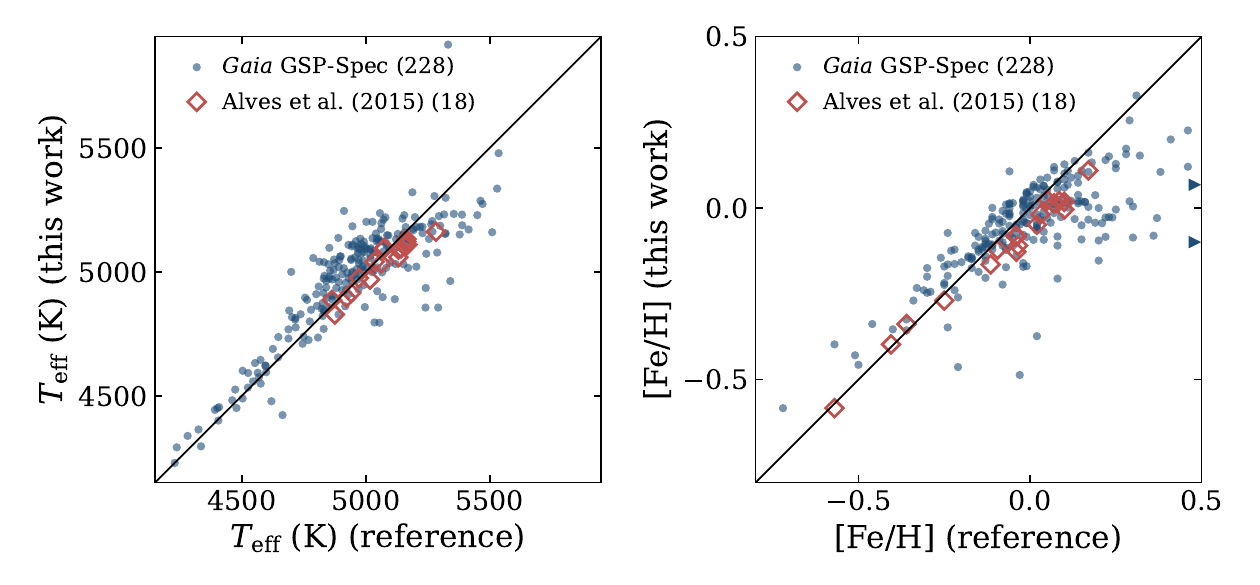}
\caption{Adopted $T_{\rm eff}$ (left) and [Fe/H] (right) of FEROS giants compared with published values. Our temperatures come from SED fits and metallicities from Fe~{\sc i} lines. Filled circles show {\it Gaia} GSP-Spec measurements \citep{RecioBlanco23}, and open diamonds show \citet{Alves2015}. Triangles mark two GSP-Spec metallicities above $+0.5$; the line shows equality.}
\label{fig:compare}
\end{figure*}

Our adopted temperatures and metallicities generally agree with {\it Gaia} GSP-Spec \citep{RecioBlanco23}, \citet{Alves2015}, and literature metallicities compiled in SIMBAD \citep{Wenger00} (Figure~\ref{fig:compare}). GSP-Spec gives somewhat higher metallicities for the most metal-rich giants.

\begin{deluxetable*}{lccccccccccc}
\tablewidth{0pt}
\tablecaption{Stellar parameters of the FEROS giants.}\label{tab:feros}
\tablehead{\colhead{{\it Gaia} DR3} & \colhead{$d$} & \colhead{$E(B-V)$} & \colhead{$T_{\rm eff}^{\rm SED}$} & \colhead{$R$} & \colhead{{$\log(L/L_\odot)$}} & \colhead{$\log g$} & \colhead{$T_{\rm eff}^{\rm Fe}$} & \colhead{$\log g^{\rm Fe}$} & \colhead{[Fe/H]} & \colhead{$v\sin i$} & \colhead{X-ray} \\ \colhead{} & \colhead{(pc)} & \colhead{(mag)} & \colhead{(K)} & \colhead{($R_\odot$)} & \colhead{} & \colhead{(cgs)} & \colhead{(K)} & \colhead{(cgs)} & \colhead{} & \colhead{($\kms$)} & \colhead{}}
\startdata
577958531954386688 & 114.7 & 0.008 & $4990^{+71}_{-65}$ & $5.52^{+0.18}_{-0.18}$ & 1.23 & 3.00 & $5000\pm37$ & $3.22\pm0.15$ & $-0.22\pm0.06$ & $<3$ & N \\
587083378953094784 & 196.8 & 0.019 & $5122^{+71}_{-63}$ & $9.63^{+0.30}_{-0.32}$ & 1.76 & 2.58 & $5127\pm56$ & $3.03\pm0.23$ & $-0.04\pm0.06$ & 8.0 & Y \\
608681669974919040 & 169.7 & 0.010 & $4384^{+32}_{-34}$ & $9.29^{+0.23}_{-0.18}$ & 1.46 & 2.56 & \nodata & \nodata & \nodata & 71.5 & Y \\
616728239662277376 & 172.4 & 0.021 & $5121^{+73}_{-75}$ & $2.61^{+0.10}_{-0.08}$ & 0.63 & 3.59 & $5222\pm54$ & $3.93\pm0.20$ & $+0.07\pm0.05$ & $<3$ & Y \\
634289879899622784 & 117.3 & 0.009 & $4845^{+69}_{-80}$ & $8.52^{+0.33}_{-0.33}$ & 1.56 & 2.55 & $4820\pm41$ & $2.82\pm0.17$ & $-0.67\pm0.07$ & $<3$ & N \\
2886408792477320320 & 99.9 & 0.006 & $5132^{+74}_{-75}$ & $2.76^{+0.09}_{-0.09}$ & 0.68 & 3.63 & $5171\pm37$ & $3.85\pm0.14$ & $+0.02\pm0.06$ & $<3$ & N \\
2891972012076595072 & 177.2 & 0.006 & $5110^{+71}_{-71}$ & $8.30^{+0.30}_{-0.28}$ & 1.63 & 2.92 & $5129\pm43$ & $3.08\pm0.17$ & $+0.02\pm0.07$ & 3.4 & Y \\
2893116019566306816 & 111.6 & 0.006 & $5122^{+69}_{-76}$ & $7.64^{+0.26}_{-0.25}$ & 1.56 & 2.97 & $5157\pm37$ & $3.10\pm0.15$ & $-0.13\pm0.06$ & $<3$ & Y \\
2899629320290695040 & 160.7 & 0.007 & $5109^{+45}_{-67}$ & $8.58^{+0.31}_{-0.19}$ & 1.66 & 2.88 & $5136\pm41$ & $3.10\pm0.16$ & $-0.02\pm0.06$ & $<3$ & Y \\
2903055123643665024 & 179.9 & 0.010 & $5047^{+58}_{-66}$ & $11.12^{+0.40}_{-0.32}$ & 1.86 & 2.66 & $5046\pm42$ & $2.88\pm0.19$ & $+0.01\pm0.06$ & $<3$ & Y
\enddata
\tablecomments{The full table, including uncertainties and quality flags, is available in machine-readable form on Zenodo \citep{Shariat26zenodo}.}
\end{deluxetable*}

\subsection{Matched controls}\label{app:templates}

We measure spectral excesses relative to BT-Settl photospheric models and X-ray-undetected FEROS ``twins.'' For each X-ray giant, we select the undetected giant that minimizes
\begin{equation}
\begin{split}
D^2={}&\left(\frac{\Delta T_{\rm eff}}{60~{\rm K}}\right)^2+\left(\frac{\Delta\log g}{0.15}\right)^2\\
&+\left(\frac{\Delta[\mathrm{M/H}]}{0.1}\right)^2+\left(\frac{\Delta M_{G,0}}{0.3}\right)^2,
\end{split}
\end{equation}
requiring $D<2$. We construct a control sample by similarly pairing undetected giants with one another. The observed twins match to $\approx2\%$ rms near Mg~{\sc i}~b, compared with $\approx9\%$ for the models.

For the model comparison, we interpolate BT-Settl spectra at each star's adopted parameters. We adjust the templates for additional rotational broadening in the 5150--5200 and 6150--6200~\AA\ regions using \texttt{PyAstronomy}'s \texttt{fastRotBroad} (limb darkening 0.6), then fit a linear scale and offset while excluding $\pm1.5$~\AA\ around the activity lines. For H$\alpha$ and Li~{\sc i}, however, we compare the observed twins directly, without broadening or rescaling. Rescaling would increase the median H$\alpha$ difference from $+41$ to $+95$~m\AA\ for X-ray giants and from $-1$ to $+32$~m\AA\ for controls. Broadening alone changes the fraction of close binaries with excess Li absorption from $32\%$ to $36\%$, but does not affect the other classes.

\subsection{Activity indices and null tests}

We measure three quantities from the continuum-normalized residual spectrum (star minus template). For Ca~{\sc ii}~H\&K, the core excess is the mean residual within $\pm0.5$~\AA\ of 3933.66 and 3968.47~\AA, minus the median residual at 3940--3960~\AA. For H$\alpha$, we measure the equivalent-width difference within $\pm1.5$~\AA\ of 6562.80~\AA\ and the mean depth differences in the core ($\pm0.3$~\AA) and inner wings (0.6--1.5~\AA); for Li~{\sc i}~6708~\AA, we measure the equivalent-width difference at that line. Positive equivalent-width differences indicate stronger absorption in the giant than in its template. Figure~\ref{fig:twin_metrics} compares all three measurements for the observed twins. 

The undetected controls are generally closer and brighter than the X-ray giants, so their blue spectra have higher signal-to-noise ratios. We test whether this difference creates a spurious H\&K excess by adding Gaussian noise to each quiet--quiet pair until its residual scatter at 3940--3960~\AA\ matches that of a randomly selected X-ray pair. Repeating this 20 times per pair gives a 95th-percentile noise-matched threshold of $0.04$. Using this threshold does not change the number of X-ray giants classified as Ca~{\sc ii} emitters in any population. The H\&K excess correlates only weakly with residual noise ($\rho=0.16$), but strongly with $\log(\Lx/L_{\rm bol})$ ($\rho=0.60$; Figure~\ref{fig:hk}).

\section{Rotation--activity model}\label{app:model}

\subsection{Turnover times}
We take convective turnover times from the rotating models of \citet{Charbonnel17}, at $Z=0.014$ for $[{\rm Fe/H}]\geq-0.25$ and $Z=0.004$ otherwise, and map each MIST isochrone point onto the Charbonnel track of the same mass and phase by its nearest neighbor in $(\log T_{\rm eff},\log L)$. In the electronic table of \citet{Charbonnel17}, the turnover-time columns do not match the labels in its ReadMe. We identified each column by checking that the product of turnover time and Rossby number equals $2\pi R/V_{\rm surf}$ in every row. Our fiducial $\tau_c$ is the turnover time at half the mass of the convective envelope; the maximum turnover time in the envelope is a median factor of 2.75 longer for giants.

\subsection{Model for single giants}

We describe the rotation--activity model for single giants and test how its predictions depend on the assumed stellar colors, rotation, and evolutionary phase.

For each giant, we fit rotating MIST~II (v2.5) isochrones \citep{Choi16,Dotter16,Dotter26} with $v/v_{\rm crit}=0.4$, ages of 0.2--12.6~Gyr, and $[{\rm Fe/H}]=-1.0$ to $+0.25$. The CMD likelihood uses $(G_{\rm BP}-G_{\rm RP})_0$ and $M_{G,0}$, with uncertainties of 0.03 and 0.2~mag. The priors include a Salpeter initial mass function \citep{Salpeter55}, a constant star-formation history, and metallicities from {\it Gaia} GSP-Spec \citep{RecioBlanco23}, or $\mathcal{N}(-0.05,0.2)$ where unavailable. 

At each posterior point, we calculate
\begin{equation}
{\rm Ro}=\frac{2\pi R}{v_{\rm true}\,\tau_c},\qquad
v_{\rm true}=\max(s\,v_{\rm MIST},\,v_{\rm min}),
\end{equation}
and predict the X-ray detection probability using Equation~\ref{eq:wright}, a scatter of 0.5~dex, and the binary-calibrated offset $\delta=-0.42$~dex (Section~\ref{subsec:close}). We fit $s$ to $86$ detections among $3{,}160$ giants with {\it Gaia} radial velocities and no {\it Gaia} evidence for a companion. The full decision tree nevertheless classifies $6$ of these as close binaries ($4$ detected), $2$ as wide binaries (none detected), and identifies $1$ rapid rotator using TESS, SIMBAD, SB9, or FEROS data.

The fiducial model ($v_{\rm min}=0$, no color offset) gives $s=0.28$, but predicts too many detections at 4800--4990~K and too few above 5200~K ($\chi^2=36$). We test whether this reflects errors in the MIST colors or residual rotation not included in the models. Allowing a color offset of $+0.08$--$+0.12$~mag and a minimum rotation speed of $v_{\rm min}=1.5~\kms$ improves the log-likelihood by $19$, giving $s=0.44$ and $\chi^2=7$. Increasing $v_{\rm min}$ to $2~\kms$ {gives a similar fit to the temperature distribution} ($\chi^2=8$), but overpredicts off-strip detections ($37.3$ vs. $10$ observed) and fits worse overall ($\Delta\ln\mathcal{L}=-57$). At $2.5~\kms$, no value of $s$ reproduces the total number of detections.

To test when the extra spin-down occurs, we fit $s$ separately for subgiants (MIST phase 2, $R<6~R_\odot$), RGB stars ($R\geq6~R_\odot$), and core-He-burning giants. We find $s=0.23$, $0.45$, and $0.25$, respectively, with only a small improvement in log-likelihood ($7.7$ for two additional parameters).

\subsection{Empirical rotation--activity relation}\label{app:rotfit}

We fit the rotation--activity relation directly to the $147$ giants with measured rotation periods or resolved FEROS $v\sin i\geq3~\kms$ (Figure~\ref{fig:rotation}). We assume $\log R_X=A$ below the saturation threshold ${\rm Ro}_{\rm sat}$ and $\log R_X=A-\beta\log({\rm Ro}/{\rm Ro}_{\rm sat})$ above it, with Gaussian intrinsic scatter \citep[e.g.,][]{Lehtinen21}. Rotation periods come from synchronized binaries or TESS spot modulation. We use TESS periods only when they agree with $v\sin i$, repeat across sectors, and show no evidence of contamination from bright neighbors.

For giants with $v\sin i$, we marginalize $P_{\rm rot}$ assuming random inclination angles. We propagate uncertainties in rotation, radius ($\sim0.03$~dex), and convective turnover time ($0.13$~dex) using Monte Carlo sampling. We fit the X-ray detections and 90\% upper limits with {\tt emcee} \citep{emcee}. The fitted parameters are given in Section~\ref{subsec:two_routes}.

{We repeat the fit including $140$ giants with unresolved rotation and no vetted period, drawing $v\sin i$ uniformly between $0.5$ and $3~\kms$ or log-uniformly between $0.3$ and $3~\kms$. Both fits give shallower slopes ($1.52$ and $1.30$ vs. $1.74$) but nearly unchanged saturation levels. The fitted $\log R_X$ at ${\rm Ro}=1$ increases by $0.12$ and $0.23$~dex, respectively, bringing it closer to the main-sequence relation \citep{Wright11}. At larger Rossby numbers, the agreement depends on the assumed distribution of rotation velocities.}

Because our FEROS sample was selected partly by X-ray detection, this relation may be biased toward active stars. 
We therefore use the relation calibrated on synchronized binaries for the forward model (Section~\ref{subsec:close}).

\section{Catalog}\label{app:catalog}

\begin{deluxetable*}{ll}
\tablecaption{Columns of the machine-readable catalog.}\label{tab:catalog}
\tablehead{\colhead{Columns} & \colhead{Description}}
\startdata
\parbox[t]{4.2cm}{\raggedright \texttt{source\_id}, \texttt{ra}, \texttt{dec}} & \parbox[t]{11.6cm}{\raggedright {\it Gaia} DR3 source identifier and position (ICRS, epoch J2016.0; deg)} \\
\parbox[t]{4.2cm}{\raggedright \texttt{distance\_pc}} & \parbox[t]{11.6cm}{\raggedright Distance, $1000/\varpi$ (pc)} \\
\parbox[t]{4.2cm}{\raggedright \texttt{bp\_rp0}, \texttt{Mg0}} & \parbox[t]{11.6cm}{\raggedright Dereddened $(G_{\rm BP}-G_{\rm RP})_0$ and $M_{G,0}$ (mag; Section~\ref{subsec:parent})} \\
\parbox[t]{4.2cm}{\raggedright \texttt{Teff}, \texttt{e\_Teff}, \texttt{radius}, \texttt{e\_radius}, \texttt{logL}, \texttt{sed\_bad}} & \parbox[t]{11.6cm}{\raggedright SED $T_{\rm eff}$ (K) and radius ($R_\odot$) with uncertainties, $\log L/L_\odot$, and a flag for poor fits with $\chi^2>9$ (Appendix~\ref{app:sed})} \\
\parbox[t]{4.2cm}{\raggedright \texttt{logLx}, \texttt{logLx\_lim90}, \texttt{xray\_giant}} & \parbox[t]{11.6cm}{\raggedright eRASS1 $\log L_X$ for every counterpart and 90\% sensitivity limit ($\log\ergs$); X-ray giant flag ($\log L_X\geq29.7$; Section~\ref{subsec:xray})} \\
\parbox[t]{4.2cm}{\raggedright \texttt{population}, \texttt{binary\_evidence}} & \parbox[t]{11.6cm}{\raggedright Population (Close, Strip, Off-strip, or Uncl for unclassified) and evidence for a companion (Section~\ref{subsec:classification})} \\
\parbox[t]{4.2cm}{\raggedright \texttt{P\_spot}} & \parbox[t]{11.6cm}{\raggedright TESS spot-modulation period (d)} \\
\parbox[t]{4.2cm}{\raggedright \texttt{mass\_model}, \texttt{p\_cheb}, \texttt{p\_det}, \texttt{logtau\_c}} & \parbox[t]{11.6cm}{\raggedright Model initial mass ($\Msun$), core-He-burning probability, detection probability $p_{\rm det}$, and log convective turnover time (log d) (Section~\ref{subsec:model}, Appendix~\ref{app:model})} \\
\enddata
\end{deluxetable*}

We provide a machine-readable catalog of the $4{,}107$ giants in our flux-limited sample, with columns listed in Table~\ref{tab:catalog}. It includes dereddened photometry, SED parameters, X-ray luminosities and upper limits, population classifications and supporting evidence, and model masses and evolutionary phases. The classifications use no X-ray information and reproduce the counts in Table~\ref{tab:populations}. The FEROS measurements are given separately in Table~\ref{tab:feros}. Public {\it Gaia} and eRASS1 measurements can be retrieved using the {\it Gaia} DR3 source IDs. Both tables, with column descriptions and a short Python example for reading them, are available on Zenodo \citep{Shariat26zenodo}.

\bibliography{references}{}
\bibliographystyle{aasjournal}

\end{document}